\documentclass[11pt,a4paper]{article}
\usepackage[margin=26mm,top=24mm,bottom=25mm]{geometry}
\usepackage[T1]{fontenc}
\usepackage{lmodern,amsmath,amssymb,amsthm,mathtools,microtype,booktabs,tikz}
\usetikzlibrary{arrows.meta,positioning}
\definecolor{ink}{HTML}{164D5C}
\definecolor{warm}{HTML}{98501D}
\usepackage[colorlinks,linkcolor=ink,citecolor=ink,urlcolor=ink]{hyperref}
\hypersetup{pdfauthor={Ryu Hayakawa},pdftitle={Postselection in Thermal Correlations: The Sign of Spin Influence in the Ising Model at Fixed Temperature}}
\newif\ifTemperatureBoundary
\TemperatureBoundarytrue
\newtheorem{proposition}{Proposition}
\newtheorem{theorem}{Theorem}
\newtheorem{lemma}{Lemma}
\newtheorem{corollary}{Corollary}
\theoremstyle{definition}
\newtheorem{definition}{Definition}
\newcommand{\post}{\textsf{Promise-PostBPP}}
\newcommand{\agree}{\ensuremath{\mathsf{Agreement}}}
\newcommand{\E}{\mathbb E}
\newcommand{\ind}{\mathbf 1}
\DeclareMathOperator{\atanh}{atanh}
\title{\bfseries Postselection in Thermal Correlations:\\[4pt]\resizebox{\linewidth}{!}{\Large The Sign of Spin Influence in the Ising Model at Fixed Temperature}}
\author{Ryu Hayakawa\footnote{Yukawa Institute for Theoretical Physics \& The Hakubi Center, Kyoto University, Japan\\
\href{mailto:ryu.hayakawa@yukawa.kyoto-u.ac.jp}{\textcolor{blue}{\texttt{ryu.hayakawa@yukawa.kyoto-u.ac.jp}}}}}
\date{}
\newcommand{\proofstep}[1]{\par\noindent\textit{#1}\nobreak\enspace\ignorespaces}
\begin{document}
\AddToHookNext{shipout/foreground}{%
  \put(0,-15mm){\makebox[\dimexpr\paperwidth-26mm\relax][r]{\normalfont\normalsize YITP-26-191}}%
}
\makeatletter
\begingroup
\renewcommand{\thefootnote}{\fnsymbol{footnote}}
\begin{center}
{\LARGE\@title\par}
\ifx\@author\@empty\else\vspace{16pt}{\large\@author\par}\fi
\end{center}
\endgroup
\setcounter{footnote}{0}
\makeatother
\begin{abstract}
\setlength{\parindent}{0pt}
\addtolength{\leftskip}{-2em}
\addtolength{\rightskip}{-2em}
We study the complexity of determining the sign of spin influence in the zero-field Ising model (equivalently, whether two specified spins are more likely to agree or to disagree). We establish completeness results for postselected classical computation\ifTemperatureBoundary\ and a computational phase transition coinciding with the tree uniqueness threshold\fi.
\par\noindent\textbf{(i)} At inverse temperature $\beta=1$, the problem is \post-complete for every fixed promise gap on graphs of bounded degree with couplings $J_e\in\{-1,+1\}$.
\par\noindent\textbf{(ii)} Completeness holds even on regular graphs of fixed degree with $J_e=-1$ on every edge and influence of magnitude at least $0.98$.
\ifTemperatureBoundary
\par\noindent\textbf{(iii)} On cubic graphs with $J_e=-1$, we establish a computational phase transition that coincides with the Gibbs uniqueness transition on the infinite cubic tree. For $\beta\le\beta_c=\tfrac12\log 3$, a deterministic polynomial-time algorithm determines the sign of a single influence for every fixed promise gap. For each $\beta>\beta_c$, the problem is \post-complete for some fixed gap under randomized reductions.
\fi
\par\noindent Our reduction encodes postselection on a possibly exponentially rare event in an unconditional two-spin correlation. In~\textbf{(ii)}, one Gibbs sample suffices even with total variation error $0.1$. Efficient classical sampling would thus imply $\mathsf{PostBPP}=\mathsf{BPP}$, and efficient quantum sampling would imply $\mathsf{PostBPP}\subseteq\mathsf{BQP}$.
\end{abstract}

%==========================================================================
% Introduction
%==========================================================================
\section{Introduction}
If we fix one spin of a magnet to $+1$, does a second spin become more likely to point up or down? In statistical mechanics, two-point correlations describe how thermal fluctuations at different sites are related. They enter both the exact analysis of the two-dimensional Ising model~\cite{wmtb} and the interpretation of neutron scattering experiments near criticality~\cite{cowley}. In a finite Ising model at zero field, global spin reversal makes each spin individually fair. For two distinct sites $u,v$, the same symmetry identifies the signed influence of $u$ on $v$ with their equilibrium correlation at inverse temperature $\beta$:
\begin{align}
 I(u,v)&=\Pr(s_v=+1\mid s_u=+1)-\Pr(s_v=+1\mid s_u=-1)\notag\\
 &=\langle s_us_v\rangle_\beta=2\Pr(s_u=s_v)-1.\label{eq:influence}
\end{align}
For $\beta>0$, the sign also determines the direction of the response to a weak local field, since $\partial_{h_u}\langle s_v\rangle_\beta|_{h=0}=\beta I(u,v)$. See Lemma~\ref{lem:influence} in Section~\ref{sec:influence} for the derivation.

The propagation of influence is also central to the analysis of Gibbs sampling. Dobrushin's uniqueness criterion~\cite{dobrushin} bounds the effect of changing one spin on the conditional law at another site with all remaining spins fixed. In~\eqref{eq:influence}, by contrast, those remaining spins fluctuate freely. This latter quantity is precisely the $(u,v)$ entry of the signed pairwise influence matrix introduced by Anari, Liu and Oveis Gharan~\cite[Definition~1.1]{alo}. Their theory of spectral independence uses bounds on the largest eigenvalues of such matrices under conditioning to establish rapid mixing of Glauber dynamics. Here we ask a computational question about the original Gibbs distribution: \emph{how hard is it to determine the sign of a single specified entry?}

Goldberg and Jerrum~\cite[Theorem~23]{gjcorr} proved that determining the sign of a covariance in an antiferromagnetic Ising model is $\#\mathrm{P}$-hard. Their problem allows arbitrarily small correlations. Even on a chain, the magnitude of the correlation can decay exponentially with distance. We consider the opposite regime, in which two specified spins are promised to agree with probability at least $0.99$ or at most $0.01$. A single equilibrium sample distinguishes the two cases with probability at least $0.99$. We show that predicting which case holds from the model description captures the full power of classical computation with postselection, even at fixed temperature on bounded-degree graphs with zero field and uniform antiferromagnetic interactions.

\subsection{Postselection as a two-spin correlation}
A randomized circuit takes a uniformly random bit string $r$ and outputs a selection bit $S(r)$ and an answer bit $A(r)$. Postselection keeps only strings with $S(r)=1$, an event that may be exponentially rare. Let $N_a$ count the selected strings with $A(r)=a$. Whenever $N_0+N_1>0$,
\[
 2\Pr_r(A=1\mid S=1)-1=2\frac{N_1}{N_1+N_0}-1=\frac{N_1-N_0}{N_1+N_0}.
\]
Gu and Perales~\cite{guperales} showed how to encode Boolean circuits in the ground states of two-body Ising models. For postselection, the number of ground states representing each input matters. Suppose the ground states represent exactly the selected strings, each with the same multiplicity. If the two marked spins agree precisely when $A=1$, the ratio above is their ground-state correlation.

\begin{proposition}[Exact ground-state identity]\label{prop:identity}
Given a postselected circuit with $\Pr_r(S=1)>0$, one can construct in polynomial time a zero-field pairwise Ising Hamiltonian with integer coefficients, minimum energy zero, and two distinct sites $u,v$. Its ground states are in two-to-one correspondence with the selected strings, and under the uniform ground-state law,
\[
 \boxed{\langle s_us_v\rangle_{\mathrm{gs}}=2\Pr_r(A=1\mid S=1)-1.}
\]
\end{proposition}
\noindent\emph{For the proof, see \hyperref[sec:ground]{Section~\ref*{sec:ground}}.}

The two ground states for each selected string are related by global spin reversal, and in both, the marked spins agree precisely when $A=1$. Each marked spin alone is unbiased, yet their agreement probability is exactly the conditional acceptance probability. Normalizing the ground-state weights performs the conditioning.

At positive temperature, configurations that violate the circuit constraints also have positive weight. Large energy penalties can suppress them, but our aim is to preserve the sign of the correlation with unit couplings and bounded degree at a fixed temperature.

\subsection{Main results}
\paragraph{Two-spin agreement at fixed temperature.}
Consider a finite Ising model on a simple graph $G=(V,E)$, with spins $s_i\in\{-1,+1\}$, Hamiltonian and Gibbs law
\[
 H(s)=-\sum_{ij\in E}J_{ij}s_i s_j-\sum_{i\in V}h_i s_i,
 \qquad \mu_\beta(s)=Z_\beta^{-1}e^{-\beta H(s)}.
\]
Write $p_{uv}=\Pr_{\mu_\beta}(s_u=s_v)$.
For fixed $0<\delta<1/2$, the input to $\agree_\delta$ consists of $G$, edge labels $J_e\in\{-1,+1\}$, and distinct marked vertices $u,v$. Unless specified otherwise, $\beta=1$ and $h=0$. The promise is
\[
 \text{YES: } p_{uv}\ge\tfrac12+\delta
 \qquad\text{or}\qquad
 \text{NO: } p_{uv}\le\tfrac12-\delta .
\]
In \post{}, the conditional acceptance probability is at least $2/3$ on YES inputs and at most $1/3$ on NO inputs. Our reductions encode these two cases in the sign of the thermal correlation~\eqref{eq:influence}. All completeness statements use deterministic polynomial-time many-one reductions unless explicitly qualified.

\begin{theorem}[Fixed temperature and unit interactions]\label{thm:unit}
For every fixed $0<\delta<1/2$ there is a constant $D_\delta$ such that $\agree_\delta$ on simple graphs of maximum degree at most $D_\delta$ is \post-complete.
\end{theorem}
\noindent\emph{For the proof, see \hyperref[sec:proof-unit]{Section~\ref*{sec:proof-unit}}.}

\begin{corollary}[Sampling]\label{cor:sampling}
Suppose a uniform polynomial-time sampler achieves total variation error at most $0.1$ on every model in the family of Theorem~\ref{thm:unit} for $\delta=0.49$. A classical sampler implies $\textsf{Promise-BPP}=\post$. A quantum sampler implies $\post\subseteq\textsf{Promise-BQP}$.
\end{corollary}
\begin{proof}
Apply the reduction of Theorem~\ref{thm:unit} and draw one sample without pinning any spin or postselecting. Output YES exactly when the two marked spins agree. The event giving the correct answer has probability at least $0.99-0.1=0.89$. Ordinary randomized computation is the special case $S\equiv1$.
\end{proof}

\paragraph{Uniform antiferromagnetic interactions.}
Even the signs of the couplings can be fixed in advance. The graph and the choice of two vertices then carry the entire instance.
\begin{theorem}[Regular antiferromagnets]\label{thm:regular}
For some fixed odd $d$, $\agree_{0.49}$ is \post-complete on simple $d$-regular graphs with $J_e=-1$ on every edge.
\end{theorem}
\noindent\emph{For the proof, see \hyperref[sec:proof-regular]{Section~\ref*{sec:proof-regular}}.}

The sampling consequence applies to this family as well.

\ifTemperatureBoundary
\paragraph{A computational phase transition on cubic graphs.}
When does a physical phase transition mark a change in computational complexity? Sly and Sun~\cite{sly2012computational} established NP-hardness of approximate counting and sampling for the antiferromagnetic Ising model on regular graphs throughout the nonuniqueness regime of the corresponding infinite tree.

We show that the same tree threshold governs the complexity of determining the sign of a single spin influence on cubic graphs. Fix $J_e=-1$ and $h=0$ and vary the inverse temperature. Throughout the uniqueness regime, including the critical point, we give a deterministic polynomial-time algorithm for every fixed promise gap. Beyond the threshold, the sign of one influence can encode arbitrary postselected classical computation with a constant gap that may depend on $\beta$.

\begin{theorem}[The sign of influence on cubic graphs]\label{thm:transition}
Let $\beta_c=\atanh(1/2)=\frac12\log3$ and fix a polynomial-time computable\footnote{A fixed real number is polynomial-time computable if it can be approximated to absolute error $2^{-b}$ in time polynomial in $b$.} inverse temperature $\beta\ge0$. On simple cubic graphs the following hold.
\begin{itemize}
\item If $\beta\le\beta_c$, every fixed gap $0<\delta<1/2$ admits a deterministic polynomial-time algorithm.
\item If $\beta>\beta_c$, there exists a fixed $\delta(\beta)>0$ for which the problem is \post-complete under randomized polynomial-time many-one reductions with success probability at least $3/4$.
\end{itemize}
\end{theorem}
\noindent\emph{For the proof, see \hyperref[sec:cubic]{Section~\ref*{sec:cubic}}.}

At criticality, Chen et al.~\cite{criticalising} proved polynomial-time mixing of Glauber dynamics for the Ising model. A subsequent result covers general antiferromagnetic two-spin systems~\cite{edgetilt}. These sampling algorithms yield a randomized test for any fixed agreement gap at criticality. Theorem~\ref{thm:transition} gives a deterministic test at the same threshold.

Can the completeness result for $\beta>\beta_c$ on cubic graphs be established under deterministic polynomial-time many-one reductions?

\begin{figure}[ht]
\centering
\begin{tikzpicture}[>=Stealth,font=\small]
\fill[ink!8](0,0)rectangle(5.3,1.85);
\fill[warm!10](5.3,0)rectangle(13.3,1.85);
\node[ink] at (2.65,1.46){Uniqueness, including criticality};
\node at (2.65,.91){\bfseries P};
\node at (2.65,.37){Every fixed gap $\delta$};
\node[warm] at (9.3,1.46){Nonuniqueness};
\node at (9.3,.91){\bfseries Promise-PostBPP-complete};
\node at (9.3,.37){Some fixed gap $\delta(\beta)$, randomized reduction};
\draw[->](0,0)--(13.7,0)node[right]{$\beta$};
\draw[ink,thick](5.3,1.85)--(5.3,0);
\fill[ink](5.3,0)circle(2pt);
\node[below] at (5.3,0){$\beta_c=\frac12\log3$};
\node[below] at (0,0){$0$};
\end{tikzpicture}
\caption{The inverse temperature is fixed first. The gap on the right may depend on it.}
\end{figure}
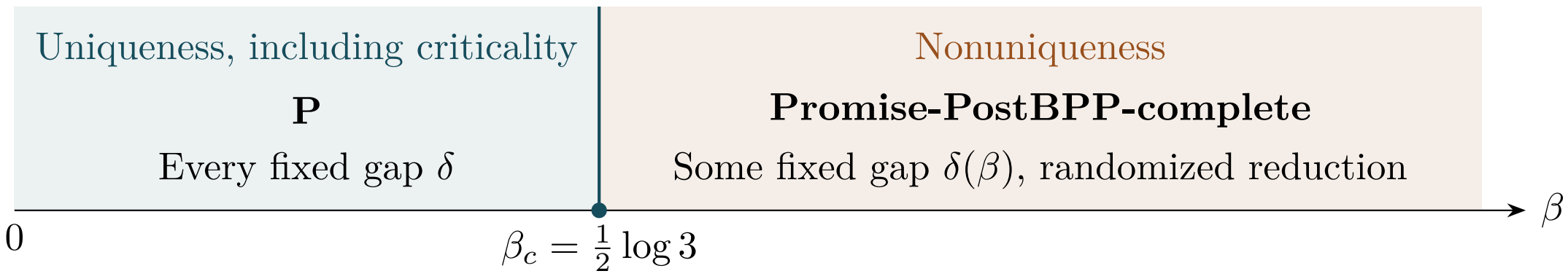

The gap in the hardness result may depend on the inverse temperature. In our construction, the correlation signal weakens as the temperature approaches criticality because the spontaneous magnetization of the phase gadget vanishes.
\fi

\subsection{Overview of the proof}\label{sec:overview}
\begin{figure}[ht]
\centering
\begin{tikzpicture}[>=Stealth,font=\small,
 routebox/.style={draw=ink!70,fill=ink!4,rounded corners=2pt,align=center,minimum height=11mm,text width=54mm},
 link/.style={->,ink,semithick},
 comparison/.style={->,ink!75,dashed,semithick}]
\node[routebox,minimum height=8mm] (hist) at (0,0) {Gate tests and the test $S=1$};
\node[routebox] (ideal) at (0,-1.35) {Ideal Hamiltonian $H_{\mathrm{ideal}}(w)$\\One history per selected string};
\node[routebox] (gs) at (-3.85,-3.00) {\textbf{Proposition~\ref{prop:identity} and Theorem~\ref{thm:ground}}\\Exact ground-state counting};
\node[routebox] (thermal) at (3.85,-3.00) {\textbf{Lemma~\ref{lem:thermal}}\\Ideal finite-temperature Gibbs law};
\node[routebox] (one) at (3.85,-4.70) {\textbf{Proposition~\ref{prop:field}}\\One-spin readout in a field};
\node[routebox] (two) at (-3.85,-4.70) {\textbf{Theorem~\ref{thm:unit}}\\Two spins, signed unit couplings};
\node[routebox] (af) at (-3.85,-6.35) {\textbf{Theorem~\ref{thm:regular}}\\Regular antiferromagnet};
\draw[link] (hist)--(ideal);
\draw[link] (ideal.west) -| (gs.north);
\node[anchor=east,text=ink,font=\footnotesize\bfseries] at (-3.96,-1.90) {Ground-state branch};
\draw[link] (ideal.east) -| (thermal.north);
\node[anchor=west,text=ink,font=\footnotesize\bfseries] at (3.96,-1.90) {Thermal branch};
\draw[comparison] (thermal)--node[right,font=\footnotesize]{reference law}(one);
\draw[link] (one)--node[above,font=\scriptsize,align=center]{private\\references}(two);
\draw[link] (two)--(af);
\ifTemperatureBoundary
\node[routebox,fill=warm!6,draw=warm] (cubic) at (3.85,-6.35) {\textbf{Theorem~\ref{thm:transition}, hardness direction}\\Cubic antiferromagnet};
\draw[link] (af)--node[above,font=\scriptsize,align=center]{retune, then\\phase encode}(cubic);
\fi
\end{tikzpicture}
\caption{The ideal Hamiltonian is the common starting point for the exact ground-state construction and the thermal reduction. Solid arrows show construction steps; the dashed arrow marks the bounded-degree implementation using the ideal Gibbs law as its reference.}
\label{fig:route}
\end{figure}
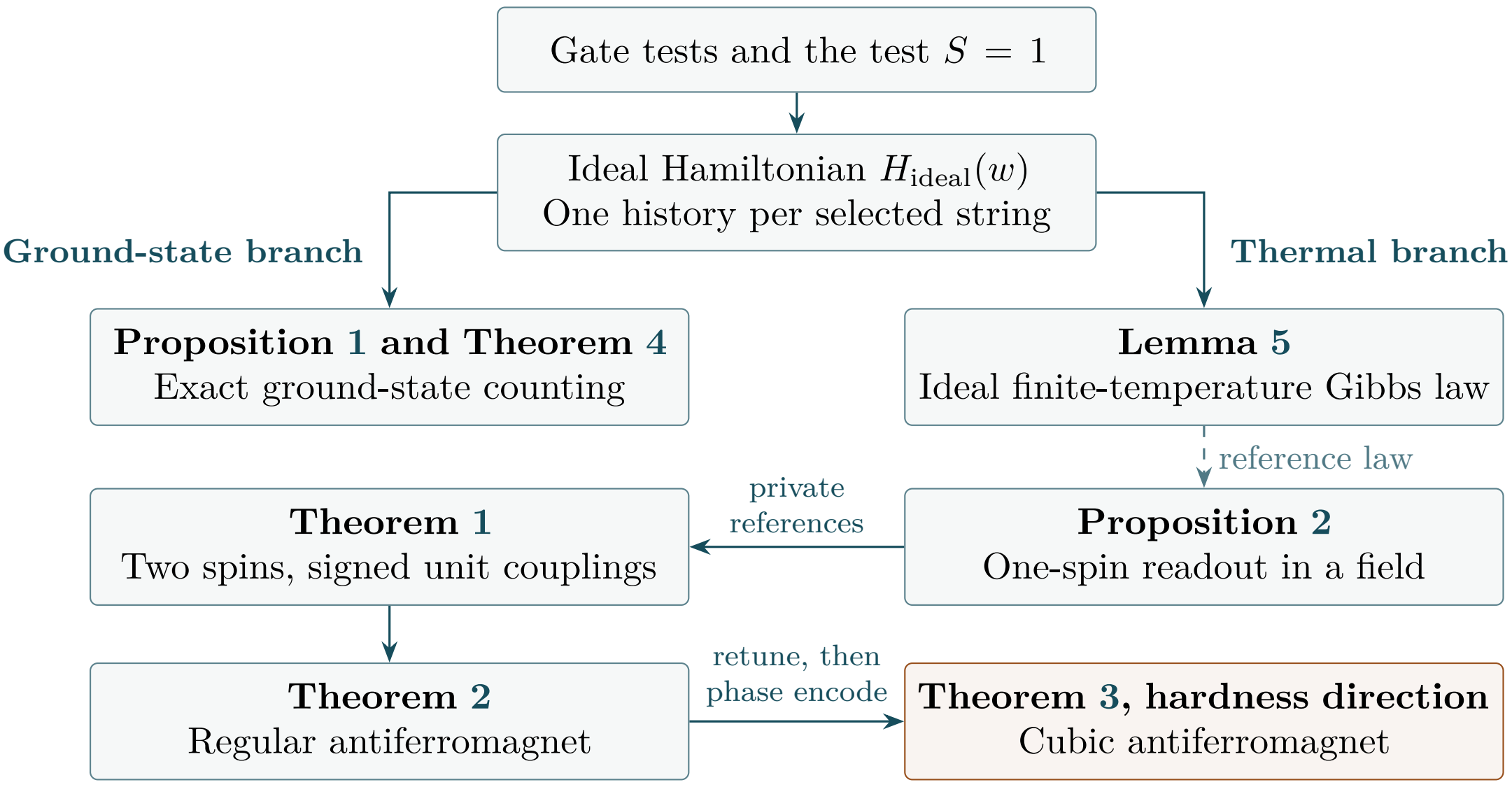

Figure~\ref{fig:route} shows how the ground-state and thermal branches start from the same circuit constraints. At positive temperature we repeatedly ask two questions. Which interactions do we put in the physical Hamiltonian? What weights do they induce on the variables of interest once we sum over the other spins? The construction answers the first question, and the analysis of the Gibbs distribution answers the second.

\paragraph{Postselection as energy constraints.}
Each random bit string determines a unique computation history. The assignments satisfying every gate and the condition $S=1$ have zero energy. At zero temperature this reproduces the selected histories exactly. At positive temperature we must suppress the total weight of invalid assignments even relative to a single selected history, while keeping the weights of valid histories nearly equal. Otherwise the acceptance bias could be distorted when the selected event is rare.

\paragraph{Suppressing violations at fixed temperature.}
Lowering the temperature or strengthening each penalty would suppress violations. We keep $\beta=1$ and bound the strength of each interaction independently of the circuit size. We therefore increase the \emph{number of tests per constraint}. If one test reduces the relative weight of a violation by a fixed factor $q<1$, then $L$ repetitions give a factor $q^L$.

\paragraph{Keeping the degree bounded.}
Attaching all $L$ repetitions to a single spin would make its degree grow with $L$. We instead use a cylindrical lattice for each wire, whose two checkerboard phases encode its bit value. The phases correspond to the two ways of alternating zeros and ones on the lattice, with thermal fluctuations around each pattern. As Figure~\ref{fig:terminal-test} illustrates, each repetition uses a distinct boundary spin (a terminal) from each participating cylinder. Thus each terminal is used in \emph{at most one test}. In the phase-mixture approximation, these terminals are independent noisy copies conditional on the phase. We compensate for the noise by choosing positive test weights whose conditional averages give exactly the intended penalty. A majority test on a fixed number of reserved terminals gives a reliable single-spin readout.

\paragraph{From one-spin bias to two-spin agreement.}
The preceding construction uses local test weights, which we realize with pairwise interactions and auxiliary spins. The resulting model has fields, whereas a single spin in a zero-field model is always unbiased. To remove the fields without increasing the degree through a shared reference, we represent each original spin $x_i$ by the product of two new spins $s_i$ and $r_i$, where $r_i$ is its private reference spin. This converts the single-spin readout into two-spin agreement:
\[
 \Pr(x_i=+1)=\Pr(s_i=r_i).
\]
This replacement introduces four-spin interactions, which we implement using pairwise interactions. At this point the coupling strengths are \emph{bounded}, but their values can still depend on the circuit. To restrict every coupling to $\{-1,+1\}$, we approximate each desired coupling with one or more ladders of \emph{unit interactions}. We control the readout error by comparing effective weights after summing over the auxiliary spins.

\begin{figure}[ht]
\centering
\begin{tikzpicture}[font=\small,
  vertex/.style={circle,draw=ink,fill=white,inner sep=0pt,minimum size=6mm},
  neg/.style={warm,semithick},
  smallvertex/.style={circle,draw=ink,fill=ink!12,inner sep=0pt,minimum size=2.7mm}]
\node[font=\bfseries\small] at (2.8,2.7) {Negative-only simulation};
\node[font=\bfseries\small] at (9.7,2.7) {Regularization ($d=3$ example)};
\draw[ink!45,dashed] (6.15,-.85)--(6.15,2.8);
% Physical couplings and the induced positive bond.
\node[vertex] (u) at (.5,.65) {$u$};
\node[vertex,fill=warm!10] (w) at (2.8,.65) {$w$};
\node[vertex] (v) at (5.1,.65) {$v$};
\draw[neg] (u)--node[above]{$-1$}(w);
\draw[neg] (w)--node[above]{$-1$}(v);
\draw[ink,semithick,dashed] (u.north) to[bend left=43] (v.north);
\node[font=\footnotesize,ink] at (2.8,2.12) {effective positive coupling};
\node[font=\footnotesize] at (2.8,-.12) {sum over the middle spin $w$};
% For illustration, take d=3: the fresh gadget is K4 with
% one edge subdivided by the port v, precisely the d=3 special case.
\node[font=\footnotesize] at (7.55,2.12) {Original graph};
\node[font=\footnotesize] at (11.6,2.12) {Fresh gadget};
\node[smallvertex] (oa) at (6.65,.78) {};
\node[smallvertex] (ot) at (7.5,1.5) {};
\node[smallvertex] (ob) at (7.5,.06) {};
\node[vertex] (oldport) at (8.35,.78) {$i$};
\draw[neg] (oa)--(ot)--(oldport)--(ob)--(oa) (ot)--(ob);
\node[vertex] (newport) at (10.25,.78) {$j$};
\node[smallvertex] (nt) at (11.35,1.5) {};
\node[smallvertex] (nb) at (11.35,.06) {};
\node[smallvertex] (nr) at (12.75,.78) {};
\node[smallvertex] (nc) at (11.7,.78) {};
\draw[neg] (newport)--(nt)--(nr)--(nb)--(newport)
  (nt)--(nc)--(nb) (nc)--(nr);
\draw[neg,thick] (oldport)--node[above=4pt,font=\footnotesize]{bridge ($-1$)}(newport);
\node[font=\footnotesize,ink,align=center,anchor=north] at (7.72,-.22) {degree of $i$: $2\to3$};
\node[font=\footnotesize,ink,align=center,anchor=north] at (11.5,-.22) {degree of port $j$: $2\to3$};
\end{tikzpicture}
\caption{Two steps toward a regular antiferromagnet. Left: a two-edge negative path induces a positive effective coupling, not generally of unit strength. Right: schematic example with $d=3$. In general, the fresh gadget has degree $d$ except at its degree-$(d-1)$ port $j$. The bridge fills one missing degree at $i$ without changing the original Gibbs marginal.}
\label{fig:overview-antiferro}
\end{figure}
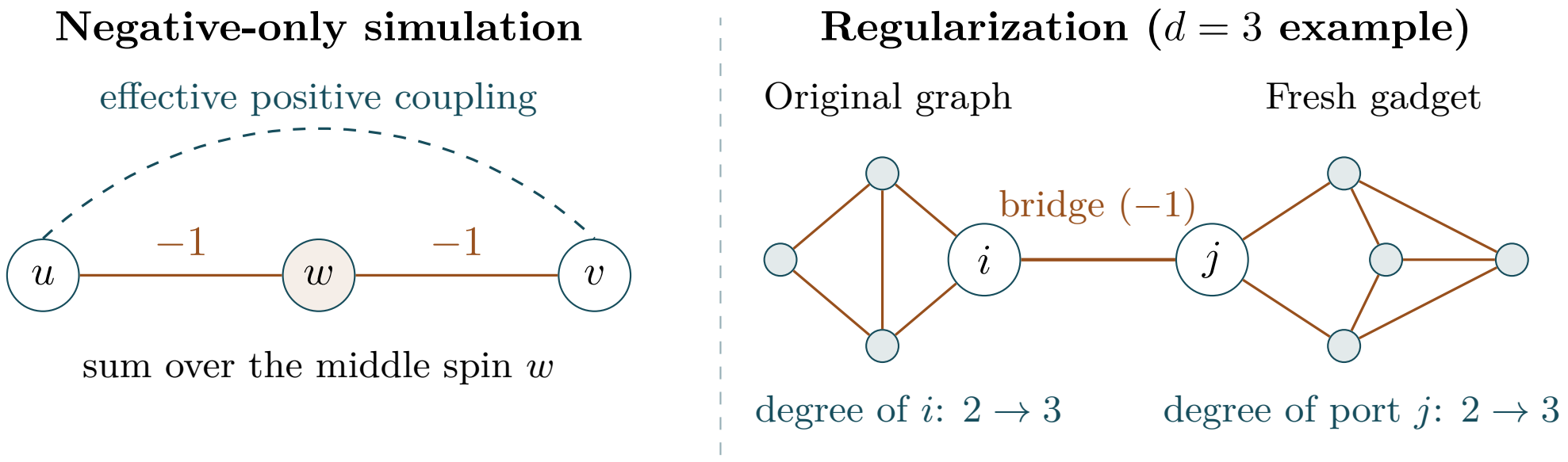

\paragraph{Uniform antiferromagnetic interactions.}
We next fix \emph{every physical coupling} to $-1$. A path of two negative edges produces an effective positive coupling, so ladders made only of negative edges can approximate the required signed couplings. We then fill missing degrees by attaching fresh graphs via bridges. Spin reversal makes the contribution of each attachment independent of the original endpoint spin, so regularization leaves the original readout distribution unchanged. Figure~\ref{fig:overview-antiferro} illustrates both operations.

\ifTemperatureBoundary
\paragraph{The cubic uniqueness threshold.}
At and below the threshold, we compute the agreement probability to fixed accuracy by truncating a self-avoiding walk tree. The effect of its unknown boundary spins decays even at criticality, giving a deterministic polynomial-time test. Above the threshold we replace each logical spin by the phase of a bipartite graph of maximum degree three. Connections between the graphs induce an effective antiferromagnetic coupling between phases. After adapting the logical model to this coupling, we can read its correlation from two reserved terminals and complete the graph to degree three.
\fi

\subsection{Related work}
\paragraph{Complexity of local observables.}
Goldberg and Jerrum~\cite{gjcorr} showed that determining the sign of a two-spin correlation in the antiferromagnetic Ising model without a promise gap is $\#\mathrm{P}$-hard under polynomial-time Turing reductions. Galanis, \v{S}tefankovi\v{c} and Vigoda~\cite{gsv} ruled out an FPTAS for the average magnetization in the tree nonuniqueness region with nonzero external field unless $\mathrm{P}=\mathrm{NP}$. They subsequently established hardness of approximating more general sums of local observables~\cite{obs2022}. In the context of influence maximization, Chen and Mossel~\cite[Theorem~17]{chenmossel} ruled out an FPRAS for single-site marginals at low temperature unless $\mathrm{RP}=\mathrm{NP}$. Their reduction recovers a partition function from a sequence of conditional probabilities. In contrast, our reduction encodes the entire decision in the sign of one specified two-spin correlation at zero field, with a constant promise gap. An additive error strictly below $2\delta$ in the correlation suffices to determine its sign, independently of the distance between the marked spins.

\paragraph{Sampling and tractability.}
\ifTemperatureBoundary\else
Sly and Sun~\cite{sly2012computational} relate hardness of counting and sampling on regular graphs to tree nonuniqueness.
\fi
Spectral conditions on the interaction matrix yield efficient algorithms for classical Ising sampling~\cite{klr}. Related conditions yield algorithms for partition function approximation~\cite{sv} and estimation of observables in transverse-field Ising models~\cite{vuong}, including $Z_uZ_v$, the quantum counterpart of $s_us_v$. Our results complement these algorithmic developments by relating the complexity of Gibbs sampling to that of a single local correlation. They also complement work on quantum advantage in constant-temperature Gibbs sampling~\cite{bcl,rw}: for the classical Ising distributions considered here, even an efficient quantum sampler with the accuracy in Corollary~\ref{cor:sampling} would simulate postselected classical computation.

\paragraph{Encoding computation in spin systems.}
Universal classical spin models can simulate energies and partition functions~\cite{universal}. Crosson, Bacon and Brown~\cite{cbb} showed how the thermal distribution of circuit outputs can reproduce the output distribution of a noisy computation. Postselection poses an additional difficulty: if only one of $2^n$ random strings is selected, an additive error of $2^{-n}$ in the original distribution can erase the entire selected event. Our construction therefore controls the relative weights of selected histories and bounds the total weight of invalid histories against that of a single selected history. The distribution of boundary spins on a cylindrical lattice studied by Goldberg, Jerrum and McQuillan~\cite{gjm} enables us to achieve this at fixed temperature and bounded degree.

\ifTemperatureBoundary
\fi
\subsection{Organization}
Section~\ref{sec:prelim} sets up the relation between spin influence and correlation, the complexity framework, and the tools for controlling simulation error. Section~\ref{sec:unit} starts with the exact ground-state identity and develops the fixed-temperature construction with signed unit couplings. Section~\ref{sec:proof-regular} realizes the construction on regular graphs with uniform antiferromagnetic couplings.
\ifTemperatureBoundary
Section~\ref{sec:cubic} establishes the computational transition at the tree uniqueness threshold on cubic graphs.
\fi

%==========================================================================
% Preliminaries
%==========================================================================
\section{Preliminaries}\label{sec:prelim}
\subsection{Spin influence, correlation, and response}\label{sec:influence}
The \emph{magnetization} at a site $v$ is the expected value of its spin,
\[
 \langle s_v\rangle_\beta
 =\Pr(s_v=+1)-\Pr(s_v=-1)=2\Pr(s_v=+1)-1.
\]
It measures the bias of a single spin, just as $\langle s_us_v\rangle_\beta$ measures the bias toward agreement.

For distinct sites $u,v$, the signed influence of $u$ on $v$ is the change in the probability that $s_v=+1$ when we switch $s_u$ from $-1$ to $+1$, allowing all other spins to equilibrate:
\[
 I(u,v):=\Pr(s_v=+1\mid s_u=+1)-\Pr(s_v=+1\mid s_u=-1).
\]
\begin{lemma}[Spin influence at zero field]\label{lem:influence}
For a finite Ising model at zero field and inverse temperature $\beta\ge0$,
\[
 I(u,v)=\langle s_us_v\rangle_\beta=2\Pr(s_u=s_v)-1,\qquad
 \left.\frac{\partial\langle s_v\rangle_\beta}{\partial h_u}\right|_{h=0}
 =\beta I(u,v).
\]
\end{lemma}
\begin{proof}
Let $p=\Pr(s_v=+1\mid s_u=+1)$. Global spin reversal gives
$\Pr(s_v=-1\mid s_u=-1)=p$. Thus the two spins agree with probability $p$ for either value of $s_u$, and $I(u,v)=p-(1-p)$. Since $s_us_v$ is $+1$ on agreement and $-1$ otherwise, its expectation is also $2p-1$.

For arbitrary fields, write $w(s)=e^{-\beta H(s)}$ and $Z=\sum_s w(s)$.
The field term $-h_us_u$ in $H(s)$ gives
$\partial_{h_u}w(s)=\beta s_uw(s)$ and
$\partial_{h_u}Z=\beta\sum_s s_uw(s)$.
Applying the quotient rule to $\langle s_v\rangle_\beta=Z^{-1}\sum_s s_vw(s)$ gives
\begin{align*}
 \frac{\partial\langle s_v\rangle_\beta}{\partial h_u}
 &=\beta\frac{\sum_s s_us_vw(s)}{Z}
 -\beta\frac{\sum_s s_vw(s)}{Z}\frac{\sum_s s_uw(s)}{Z}\\
 &=\beta\bigl(\langle s_us_v\rangle_\beta
 -\langle s_u\rangle_\beta\langle s_v\rangle_\beta\bigr).
\end{align*}
At zero field both one-spin expectations vanish by spin reversal.
\end{proof}

We read the answer from the Gibbs probability of an event $B$. For a single spin we use $B=\{s_j=+1\}$, and for two spins we use $B=\{s_u=s_v\}$.

\subsection{Promise problems and reductions}
A promise problem consists of disjoint sets of YES and NO inputs \cite{goldreich}. A deterministic polynomial-time many-one reduction maps each set into its counterpart.
\ifTemperatureBoundary
For the randomized reduction we require, for each promised input separately, that the output be on the correct side of the target promise with probability at least $3/4$. Outputs outside the promise count as failures.
\fi

In \post{}, on every promised input a polynomial-time randomized algorithm must have $\Pr(S=1)>0$ and
\[
 \Pr(A=1\mid S=1)\ge 2/3\quad\text{on YES},\qquad
 \Pr(A=1\mid S=1)\le 1/3\quad\text{on NO}.
\]
See \cite{hht} for the classical postselection class. We reduce from the circuit version of this definition. A Boolean circuit on uniform bits outputs $(S,A)$ with these promises. For any problem in \post{}, we can fix the input bits of the circuit simulating its algorithm and leave only the random bits free. This gives completeness. We call a random bit string \emph{selected} if $S=1$. Among selected strings we call those with $A=1$ \emph{accepted}. Each unused random bit is retained as a variable.

\begin{lemma}[Conditional amplification]\label{lem:conditional-amplification}
Suppose a postselected circuit has positive selection probability and conditional error at most $1/2-\gamma$ for some $0<\gamma\le1/2$. For any odd integer $k\ge1$, one can construct a circuit with positive selection probability and conditional error at most
\[
 e^{-2k\gamma^2}
\]
using $k$ independent copies. In particular, conditional error at most $\varepsilon$ for $0<\varepsilon<1/2$ can be achieved with $O(\gamma^{-2}\log(1/\varepsilon))$ copies.
\end{lemma}
\begin{proof}
Run $k$ independent copies, select if every copy selects, and take the majority of their answer bits. Joint selection has positive probability. Because it is the intersection of the separate selection events, conditioning on it leaves the answer bits independent, each with the original conditional acceptance probability. Hoeffding's inequality therefore bounds the conditional error by $e^{-2k\gamma^2}$. It suffices to take an odd $k\ge\log(1/\varepsilon)/(2\gamma^2)$.
\end{proof}

\subsection{Membership by postselected Gibbs sampling}
Postselection can turn uniform samples into samples with prescribed nonnegative weights. This idea appears in the simulation of stoquastic Hamiltonians by Bravyi et al.~\cite{bdot} and is described explicitly as rejection sampling by Farhi and Harrow~\cite[Sec.~8.3]{fh}. We give the precision bounds needed to decide a Gibbs probability with a promised gap.

Let $K=\beta H=\sum_i K_i$ be a classical local Hamiltonian on binary spins. Its input description gives polynomially many local tables, each involving at most a constant number of spins. Each table entry can be approximated to absolute error $2^{-b}$ in time polynomial in the input length and $b$. Assume a known polynomial upper bound $R$ on $\sum_i(\max K_i-\min K_i)$.

Let $\mu$ be the Gibbs law of $K$. Given a spin configuration $s$, we assume that we can check in polynomial time whether $s$ belongs to the event $B$. For example, if $B=\{s:s_u=s_v\}$, this check compares the spins at the two designated sites.

\begin{lemma}[Postselected Gibbs sampling]\label{lem:membership}
Under these assumptions, for a known gap parameter $\gamma>0$ bounded below by an inverse polynomial, distinguishing
\[
 \mu(B)\ge\tfrac12+\gamma
 \qquad\text{from}\qquad
 \mu(B)\le\tfrac12-\gamma
\]
belongs to \post.
\end{lemma}
\begin{proof}
Subtract each table minimum so that $0\le K(s)\le R$. Draw a uniform configuration $s$ and retain it with probability $e^{-K(s)}$. Conditional on retention, the configuration has law $\mu$.

The lower bound $e^{-R}$ lets us round each retention probability to a finite binary fraction with relative error at most $\gamma/16$ in polynomial time. Normalization changes event probabilities by at most $(1+\gamma/16)/(1-\gamma/16)-1<\gamma/4$. Each trial answers whether the retained configuration lies in $B$. The resulting conditional gap is at least $3\gamma/4$, so Lemma~\ref{lem:conditional-amplification} gives error at most $1/3$ with $O(\gamma^{-2})$ trials.
\end{proof}

\subsection{Effective weights and composition}\label{sec:effective-weights}
Our reductions repeatedly simulate the Gibbs distribution of one classical Hamiltonian by that of another, typically with more restrictive interactions and additional spins. To compare the two distributions, we first specify how each configuration of the simulating model represents a configuration of the original model. If the construction simply adds auxiliary spins, we recover the original configuration by ignoring those spins. In the field-removal construction of Section~\ref{sec:field-removal}, each original spin $x_i$ is instead recovered from two new spins as $x_i=s_i r_i$.

We write $\Omega$ for the original configuration space and $\widetilde\Omega$ for the new one. The rule that recovers $x\in\Omega$ from $y\in\widetilde\Omega$ is the \emph{decoding map} $\pi$, so $x=\pi(y)$. Several new configurations can represent the same $x$. Write $W(x)$ and $\widetilde W(y)$ for the unnormalized Gibbs weights in the original and simulating models, respectively. Each has the form $e^{-\beta H}$ evaluated at its own configuration, before division by the partition function. To find the effective weight of $x$ in the simulating model, we sum $\widetilde W(y)$ over all $y$ with $\pi(y)=x$.

\begin{definition}[Effective weights]
A simulation with decoding map $\pi$ has log-weight error at most $\eta$ if there exists a constant $C>0$, independent of $x$, such that
\begin{equation}\label{eq:effective-weight-bound}
 Ce^{-\eta}W(x)\le\sum_{\pi(y)=x}\widetilde W(y)\le Ce^\eta W(x)
 \quad\text{for every }x\in\Omega .
\end{equation}
The notation $e^{\pm\eta}$ denotes the corresponding two-sided bound.
\end{definition}
The following lemma controls the error of simulations carried out in several stages.

\begin{lemma}[Composition of log-weight errors]\label{lem:composition}
The composition of two simulations with log-weight errors at most $\eta_1$ and $\eta_2$ has log-weight error at most $\eta_1+\eta_2$. For any simulation with log-weight error at most $\eta$, if $\mu,\widetilde\mu$ are the normalized laws, every event $B$ satisfies
$\widetilde\mu(\pi^{-1}B)=e^{\pm2\eta}\mu(B)$, where $\pi^{-1}B=\{y:\pi(y)\in B\}$ is the event that the decoded configuration lies in $B$.
\end{lemma}
\begin{proof}
Write the two decoding maps as $z\xmapsto{\pi_2}y\xmapsto{\pi_1}x$ and let $W_2$ be the weight in the final model. For any original configuration $x$,
\[
 \sum_{(\pi_1\circ\pi_2)(z)=x} W_2(z)
 =\sum_{\pi_1(y)=x}\;\sum_{\pi_2(z)=y}W_2(z).
\]
Apply~\eqref{eq:effective-weight-bound} to the inner sum for the second simulation, then to the outer sum for the first simulation. The common factors multiply and the exponents add.

For any set $A$, write $W(A)$ and $\widetilde W(A)$ for the corresponding sums of weights in their respective configuration spaces. For the upper bound, sum~\eqref{eq:effective-weight-bound} over $B$ in the numerator and over $\Omega$ in the denominator:
\[
 \widetilde\mu(\pi^{-1}B)
 =\frac{\widetilde W(\pi^{-1}B)}{\widetilde W(\widetilde\Omega)}
 \le\frac{Ce^\eta W(B)}{Ce^{-\eta}W(\Omega)}
 =e^{2\eta}\mu(B).
\]
Using the lower bound for the numerator and the upper bound for the denominator gives the factor $e^{-2\eta}$.
\end{proof}

%==========================================================================
% Postselection in Thermal Correlations
%==========================================================================
\section{Postselection in Thermal Correlations}\label{sec:unit}
This section proves Theorem~\ref{thm:unit}, which establishes completeness at fixed temperature using signed unit couplings on graphs of bounded degree. Section~\ref{sec:encoding} encodes postselection as local constraints, giving an exact ground-state identity and a finite-temperature starting point. Section~\ref{sec:bounded} realizes these constraints with bounded-degree pair interactions and a single-spin readout. Section~\ref{sec:field-removal} removes the fields by converting the readout to two-spin agreement. Section~\ref{sec:proof-unit} implements signed unit couplings and amplifies the agreement gap. Table~\ref{tab:reduction-summary} summarizes the intermediate models and error bounds used in the proof of Theorem~\ref{thm:unit}.

\subsection{An ideal Hamiltonian for postselected computation}\label{sec:encoding}
We begin with an ideal Hamiltonian defined directly on the wires of a postselected circuit. Its ground states correspond one-to-one to selected computation histories. At positive temperature, the total weight of the excited states bounds the error in the conditional acceptance probability.

\subsubsection{Computation histories and local constraints}
Fix the input and write the circuit using gates with at most two inputs each. A candidate history $w=(r,z,S,A)$ assigns values to all $n$ variable wires, including the random bit string $r$, internal wires $z$, selection bit $S$ and answer bit $A$. We count each wire once, even if several gates read it. Each string determines a unique correct history $w(r)$. Write
\[
 \mathcal W_{\mathrm{sel}}=\{w(r):S(r)=1\},\qquad \mathcal W_{\mathrm{acc}}=\{w\in\mathcal W_{\mathrm{sel}}:A(w)=1\},\qquad N_{\mathrm{sel}}=|\mathcal W_{\mathrm{sel}}|\ge1 .
\]
The inequality $N_{\mathrm{sel}}\ge1$ follows from $\Pr(S=1)>0$.

\begin{definition}[Ideal Hamiltonian]\label{def:ideal}
Let $\mathcal G$ be the gate set and $f_g$ the Boolean function of gate $g$. On the space of wire assignments define
\begin{equation}\label{eq:ideal}
 H_{\mathrm{ideal}}(w)=
 \underbrace{\sum_{g\in\mathcal G}\ind\!\left[w_{\mathrm{out}(g)}
 \ne f_g(w_{\mathrm{in}(g)})\right]}_{\text{gate consistency}}
 +\underbrace{\ind[S(w)=0]}_{\text{selection}} .
\end{equation}
Write $m=|\mathcal G|+1$ for the number of tests and $v(w)=H_{\mathrm{ideal}}(w)$ for the number of violations.
\end{definition}

For example, the gates $z=x\land y$ and $a=\neg z$ contribute
$\ind[z\ne x y]+\ind[a\ne 1-z]$. Both terms use the same wire $z$. Even if all gates are correct, a string with $S=0$ pays one unit of energy. A selected string with $A=0$ pays none. This distinction ensures that the denominator in the conditional probability counts every selected string.

\subsubsection{Exact encoding in the ground space}\label{sec:ground}
If the energy is zero, evaluating the circuit from inputs to outputs shows that the entire assignment equals $w(r)$ for its string $r$. The selection term then forces $S(r)=1$. Conversely, every selected string (regardless of its answer bit $A$) gives exactly one zero-energy assignment. Since the strings are uniform, the uniform ground-state law of $H_{\mathrm{ideal}}$ satisfies
\begin{equation}\label{eq:count}
 \Pr_{\mathrm{gs}}(A=1)=\frac{|\mathcal W_{\mathrm{acc}}|}{|\mathcal W_{\mathrm{sel}}|}=\Pr_r(A=1\mid S=1).
\end{equation}
We can preserve this identity in a zero-field pairwise model if we allow a single reference spin to interact with all wires.

\begin{proof}[Proof of Proposition~\ref{prop:identity}]
Here, only the set of zero-energy assignments of $H_{\mathrm{ideal}}$ matters. We can therefore replace its Boolean tests by quadratic penalties even if they assign different energies to violations. We may choose a circuit using only AND and NOT gates from the outset. For an AND gate with inputs $a,b$ and a NOT gate with input $a$, both with output $c$, the penalties
\[
 P_{\rm AND}=ab-2ac-2bc+3c,\qquad P_{\rm NOT}=(a+c-1)^2
\]
are nonnegative and vanish precisely on correct gates. Writing $P_g(w)$ for the appropriate penalty evaluated on the wires of gate $g$, define
\begin{equation}\label{eq:quadratic-penalty}
 P(w):=\underbrace{\sum_{g\in\mathcal G}P_g(w)}_{\text{gate consistency}}
 +\underbrace{1-S(w)}_{\text{selection}}.
\end{equation}
This has the same zero-energy assignments as $H_{\mathrm{ideal}}(w)$.

\smallskip
\noindent\emph{Representing Boolean variables by spins.}
Let $b_i\in\{0,1\}$ be the bit on wire $i$. Introduce a spin $s_i\in\{-1,+1\}$ for each wire and one shared reference spin $t\in\{-1,+1\}$. For any Boolean assignment $(b_1,\ldots,b_n)$, there are exactly two spin assignments $(s_1,\ldots,s_n,t)$ satisfying
\[
 b_i=\frac{1+s_i t}{2},\qquad i=1,\ldots,n,
\]
one for each choice of $t$, with $s_i=(2b_i-1)t$. The two assignments differ by global spin reversal. Bit one thus corresponds to agreement with $t$ and bit zero to disagreement. Figure~\ref{fig:wire-spin} illustrates the correspondence using both gate types.

\begin{figure}[ht]
\centering
\begin{tikzpicture}[font=\small,
  gate/.style={draw=ink,rounded corners=1.5pt,fill=ink!5,minimum width=9mm,minimum height=6mm,inner sep=1.5pt,font=\footnotesize},
  spin/.style={circle,draw=ink,fill=ink!7,inner sep=0pt,minimum size=6mm},
  ref/.style={circle,draw=ink,fill=ink!18,inner sep=0pt,minimum size=6mm},
  plus/.style={circle,draw=ink,fill=ink!12,inner sep=0pt,minimum size=5.6mm},
  minus/.style={circle,draw=warm,fill=warm!12,inner sep=0pt,minimum size=5.6mm}]
% (a): two gates, four wires, one reference spin.
\node[font=\small\bfseries] at (3.85,2.48) {(a) Circuit-to-spin encoding};
\node[gate] (and) at (1.25,1.25) {AND};
\node[gate] (not) at (3.05,1.25) {NOT};
\draw[ink] (0,1.47)--([yshift=2.2mm]and.west);
\draw[ink] (0,1.03)--([yshift=-2.2mm]and.west);
\draw[ink] (and.east)--(not.west);
\draw[ink] (not.east)--(4.12,1.25);
\node[above,font=\footnotesize] at (.18,1.47) {$b_1$};
\node[below,font=\footnotesize] at (.18,1.03) {$b_2$};
\node[above,font=\footnotesize] at (2.15,1.25) {$b_3$};
\node[above,font=\footnotesize] at (3.88,1.25) {$b_4$};
\draw[ink,-{Stealth[length=2.2mm]}] (4.27,1.25)--(4.77,1.25);
\node[ref] (t) at (6.34,.53) {$t$};
\foreach \i/\x/\y in {1/5.18/1.62,2/5.18/.87,3/6.30/1.62,4/7.43/1.62}{
  \node[spin] (s\i) at (\x,\y) {$s_\i$};
  \draw[ink!65,dashed] (s\i)--(t);
}
\node[font=\footnotesize,text=ink] at (6.34,-.03) {Shared reference spin};
\node[font=\footnotesize] at (2.06,-.03) {$b_3=b_1\land b_2$, $b_4=\neg b_3$};
% (b): two representations of each bit.
\draw[ink!30] (7.98,-.18)--(7.98,2.28);
\node[font=\small\bfseries] at (10.95,2.48) {(b) Relative-spin representation};
\node[font=\footnotesize] at (9.52,1.99) {$b_i=1$: agreement};
\node[font=\footnotesize] at (12.39,1.99) {$b_i=0$: disagreement};
\foreach \x in {8.93,11.80}{
  \node[font=\footnotesize] at (\x,1.46) {$s_i$};
  \node[font=\footnotesize] at ({\x+1.18},1.46) {$t$};
  \draw[ink!65,dashed] (\x,.94)--({\x+1.18},.94);
  \draw[ink!65,dashed] (\x,.20)--({\x+1.18},.20);
}
\node[plus] at (8.93,.94) {$+$};
\node[plus] at (10.11,.94) {$+$};
\node[minus] at (8.93,.20) {$-$};
\node[minus] at (10.11,.20) {$-$};
\node[minus] at (11.80,.94) {$-$};
\node[plus] at (12.98,.94) {$+$};
\node[plus] at (11.80,.20) {$+$};
\node[minus] at (12.98,.20) {$-$};
\end{tikzpicture}

\caption{Encoding a Boolean circuit by relative spin orientations. Dashed lines indicate encoding relations, not physical interaction edges.}
\label{fig:wire-spin}
\end{figure}
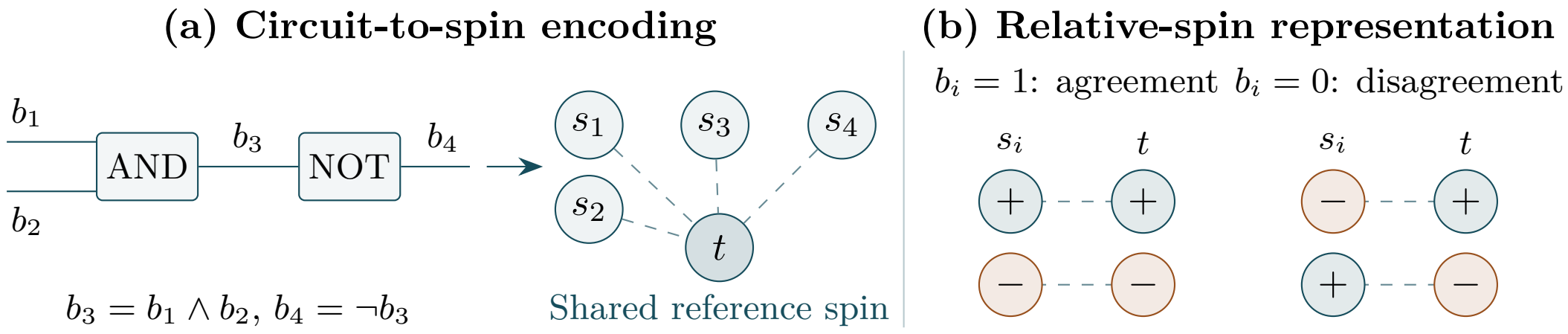

\noindent Let $w(s,t)$ be the wire assignment given by this representation. Substitute it into~\eqref{eq:quadratic-penalty} and multiply by four to clear the denominators. Using $t^2=1$, the linear and quadratic Boolean terms transform as
\[
 4b_i=2+2s_it,\qquad
 4b_ib_j=1+s_it+s_jt+s_is_j\quad(i\ne j).
\]
Since $b_i^2=b_i$, the resulting Hamiltonian has the form
\[
 H(s,t):=4P(w(s,t))=C-\sum_i J_{it}s_it-\sum_{i<j}J_{ij}s_is_j,
\]
with integer coefficients. The terms involving $t$ are pair interactions because $t$ is itself a free spin; there are no local fields. We retain $C$ to preserve the exact equality, so the minimum is zero.

\smallskip
\noindent\emph{Counting ground states.}
The Ising Hamiltonian $H(s,t)$ vanishes precisely on spin assignments representing selected histories. By the two-to-one correspondence above, each selected history gives exactly two minimizers. Let $s_A$ denote the spin on the answer wire. Then $A=1$ holds precisely when $s_A=t$. Hence for the uniform ground-state law $\mu_{\rm gs}$,
\[
 \Pr_{\mu_{\rm gs}}(s_A=t)=\frac{2|\mathcal W_{\mathrm{acc}}|}{2|\mathcal W_{\mathrm{sel}}|}=\Pr_r(A=1\mid S=1).
\]
Taking $s_u=s_A$ and $s_v=t$ gives the claimed correlation by~\eqref{eq:influence}. The construction uses a constant number of terms per gate and takes polynomial time.
\end{proof}

The exact identity immediately yields a complexity classification for the ground-state problem.

\begin{theorem}[Ground-state agreement]\label{thm:ground}
Let $H$ be a zero-field pairwise Ising Hamiltonian with binary-encoded integer coefficients, including an additive constant, and with promised minimum zero. Under the uniform law on its minimizers, distinguishing agreement probability at least $2/3$ from at most $1/3$ at two distinct designated sites is \post-complete.
\end{theorem}

\begin{proof}
For hardness, apply Proposition~\ref{prop:identity} to the postselected circuit. Its conditional acceptance probability is exactly the agreement probability, so both promise thresholds are preserved. For membership, sample a uniform spin assignment and select precisely when $H=0$. The promise makes selection possible and the resulting law uniform on minimizers.
\end{proof}

\subsubsection{From ground states to thermal equilibrium}\label{sec:thermal-encoding}
We now scale the unit violation costs in~\eqref{eq:ideal} to suppress nonselected histories at inverse temperature one.

\begin{lemma}[Thermal encoding of postselected computation]\label{lem:thermal}
Given a Boolean circuit with at most two inputs per gate, $n$ variable wires, gate set $\mathcal G$, and positive selection probability, one can construct in polynomial time a Hamiltonian $H_{\mathrm{ideal}}$ on the wire bits, consisting of $m=|\mathcal G|+1$ local penalties taking values in $\{0,1\}$, each involving at most three wires. Its zero-energy assignments are exactly the selected computation histories. Let $N_{\mathrm{sel}}$ be their number. For every $\lambda>0$, the Gibbs law $\nu_\lambda$ of $H_\lambda=\lambda H_{\mathrm{ideal}}$ at inverse temperature one satisfies
\begin{equation}\label{eq:leak}
 \left|\Pr_{w\sim\nu_\lambda}(A(w)=1)-\Pr_r(A=1\mid S=1)\right|
 \le \frac{2^n e^{-\lambda}}{N_{\mathrm{sel}}+2^n e^{-\lambda}} .
\end{equation}
\end{lemma}
\begin{proof}
Definition~\ref{def:ideal} gives the local penalties in polynomial time, and Section~\ref{sec:ground} establishes their zero-energy characterization.

The subscript $\overline{\mathrm{sel}}$ refers to the complement of $\mathcal W_{\mathrm{sel}}$, including gate violations even when $S=1$. The restricted partition sums are
\[
 Z_{\mathrm{sel}}=N_{\mathrm{sel}},\qquad
 Z_{\overline{\mathrm{sel}}}=\sum_{w\notin\mathcal W_{\mathrm{sel}}}e^{-\lambda v(w)}\le 2^n e^{-\lambda}.
\]
If $Z_{\overline{\mathrm{sel}}}=0$, the error is zero. Otherwise, define the conditional acceptance probabilities
\[
 \begin{aligned}
 p_{\mathrm{acc}\mid\mathrm{sel}}&:=\Pr_{\nu_\lambda}(A=1\mid w\in\mathcal W_{\mathrm{sel}}),\\
 p_{\mathrm{acc}\mid\overline{\mathrm{sel}}}&:=\Pr_{\nu_\lambda}(A=1\mid w\notin\mathcal W_{\mathrm{sel}}).
 \end{aligned}
\]
The conditional law on $\mathcal W_{\mathrm{sel}}$ is uniform, so $p_{\mathrm{acc}\mid\mathrm{sel}}=\Pr_r(A=1\mid S=1)$ by~\eqref{eq:count}. Splitting the distribution into the two parts gives
\[
 \Pr_{\nu_\lambda}(A=1)=\frac{N_{\mathrm{sel}}p_{\mathrm{acc}\mid\mathrm{sel}}+Z_{\overline{\mathrm{sel}}}p_{\mathrm{acc}\mid\overline{\mathrm{sel}}}}{N_{\mathrm{sel}}+Z_{\overline{\mathrm{sel}}}}.
\]
Consequently,
\[
 \left|\Pr_{\nu_\lambda}(A=1)-p_{\mathrm{acc}\mid\mathrm{sel}}\right|
 =\frac{Z_{\overline{\mathrm{sel}}}}{N_{\mathrm{sel}}+Z_{\overline{\mathrm{sel}}}}
 |p_{\mathrm{acc}\mid\overline{\mathrm{sel}}}-p_{\mathrm{acc}\mid\mathrm{sel}}|
 \le\frac{Z_{\overline{\mathrm{sel}}}}{N_{\mathrm{sel}}+Z_{\overline{\mathrm{sel}}}}.
\]
This last fraction increases with $Z_{\overline{\mathrm{sel}}}$, giving~\eqref{eq:leak}.
\end{proof}

\paragraph{An example with one selected string.}
Take a single uniformly random bit $r$, set $S=r$ directly, and use a single copy gate to copy $r$ to the answer bit $A$. A candidate history is a pair $(r,A)$. The two tests are $A=r$ and $r=1$. The only selected history is $(1,1)$, so the conditional acceptance probability is one. At positive temperature, even the assignment $(0,1)$ contributes to the weight of answer one, although it fails both tests.

\begin{table}[ht]
\centering
\caption{Unnormalized Gibbs weights of the four candidate histories. Only the first row satisfies both tests.}
\label{tab:history}
\small
\begin{tabular}{clc}
\toprule
$(r,A)$ & Failed tests & Weight \\
\midrule
$(1,1)$ & None & $1$ \\
$(0,0)$ & Selection & $e^{-\lambda}$ \\
$(1,0)$ & Copy & $e^{-\lambda}$ \\
$(0,1)$ & Copy and selection & $e^{-2\lambda}$ \\
\bottomrule
\end{tabular}
\end{table}

Writing $z=e^{-\lambda}$, Table~\ref{tab:history} shows that the weights of all four assignments sum to $1+2z+z^2$, while the two assignments with $A=1$ have total weight $1+z^2$. Thus the Gibbs probability of reading one, without conditioning on selection, is
\[
 \Pr_{\nu_\lambda}(A=1)=\frac{1+z^2}{1+2z+z^2}.
\]
At $z=1/4$ this is $17/25$. As $\lambda$ increases it tends to one. For a general circuit, the factor $2^n$ in~\eqref{eq:leak} accounts for all assignments that might compete with a selected history.

\paragraph{A constant-gap consequence.}
First apply Lemma~\ref{lem:conditional-amplification} with $\gamma=1/6$ and $k=209$. The conditional error is then at most
\[
 e^{-2k\gamma^2}=e^{-209/18}<10^{-5}.
\]
From now on, $n$ (the number of variable wires), $m$ (the number of tests), and $\mathcal W_{\mathrm{sel}},\mathcal W_{\mathrm{acc}},N_{\mathrm{sel}}$ refer to this amplified circuit.

By Lemma~\ref{lem:thermal}, using $N_{\mathrm{sel}}\ge1$ in~\eqref{eq:leak}, we have
\[
 \left|\Pr_{\nu_\lambda}(A=1)-\Pr_r(A=1\mid S=1)\right|
 \le 2^n e^{-\lambda}.
\]
Thus, to make the thermal error at most $\varepsilon$, it suffices to choose
\begin{equation}\label{eq:penalty-scale}
 \lambda\ge n\log 2+\log(1/\varepsilon).
\end{equation}
Taking $\varepsilon=10^{-6}$, the integer scale $\lambda=n+14$ suffices. Combining the two error bounds gives
\[
 \begin{aligned}
 \Pr_{\nu_\lambda}(A=1)&\ge 1-10^{-5}-10^{-6}>0.99 &&\text{on YES inputs},\\
 \Pr_{\nu_\lambda}(A=1)&\le 10^{-5}+10^{-6}<0.01 &&\text{on NO inputs}.
 \end{aligned}
\]
Thus distinguishing answer probabilities at least $0.99$ from those at most $0.01$ is already \post-hard for the ideal model.

The ideal Hamiltonian does not yet meet our interaction restrictions. Although the inverse temperature is fixed at one, the penalty scale $\lambda$ grows with the circuit size, so the total interaction strength at a wire need not be bounded. Moreover, an AND test involves three wires rather than two. The following construction addresses these restrictions, beginning with the bounded-degree implementation in Section~\ref{sec:bounded}.
\subsection{Bounded-degree construction with external fields}\label{sec:bounded}
We now turn to bounded-degree Ising models with external fields, allowing a single-site readout. The fields will be removed in Section~\ref{sec:field-removal}.

\begin{proposition}[Single-site readout]\label{prop:field}
There exist constants $D,B>0$ such that the following promise problem is \post-complete. The input consists of a designated site $j$ and a pairwise Ising Hamiltonian on $G=(V,E)$,
\[
 H(s)=-\sum_{ik\in E}J_{ik}s_i s_k-\sum_{i\in V}h_i s_i,
 \qquad J_{ik},h_i\in\mathbb Z[1/2].
\]
The dyadic coefficients (numbers of the form $a/2^b$ with $a\in\mathbb Z$ and $b\in\mathbb Z_{\ge0}$) are given explicitly in finite binary notation. The maximum degree and total local interaction strength satisfy
\[
 \Delta(G)\le D,\qquad
 \max_{i\in V}\left(|h_i|+\sum_{k:ik\in E}|J_{ik}|\right)\le B.
\]
Let $\mu_1$ be the Gibbs distribution of $H$ at inverse temperature $\beta=1$. The task is to distinguish between
\[
 \begin{aligned}
 \Pr_{\mu_1}(s_j=+1)&\ge 0.99 &&\text{(YES)},\\
 \Pr_{\mu_1}(s_j=+1)&\le 0.01 &&\text{(NO)}.
 \end{aligned}
\]
\end{proposition}
\paragraph{Proof strategy.}
Following the thermal branch of Figure~\ref{fig:route}, we aim to reproduce the logical weights $e^{-\lambda H_{\mathrm{ideal}}(w)}$ of Lemma~\ref{lem:thermal}. We first specify a physical Hamiltonian $H_{\mathrm{phys}}$ with bounded local interactions. We then analyze its Gibbs distribution at $\beta=1$ and show how the desired penalty scale emerges from repeated tests. Finally, we bound the error in the single-site readout.
\begin{center}
\small
\begin{tabular}{@{}ll@{}}
\toprule
Physical construction & Gibbs distribution analysis\\\midrule
One cylinder per wire & Even terminals give noisy copies of a wire bit\\
One local weight per test & Averaging over terminals gives the desired factor\\
Repeated tests and a readout bit & Logical penalties accumulate and the answer is reliable\\
Auxiliary spins for pair interactions & Summing them out preserves weights up to rounding\\
\bottomrule
\end{tabular}
\end{center}

\subsubsection{Construction of the physical Hamiltonian}\label{sec:physical-construction}
We first specify which physical bits interact. The Hamiltonian has three parts, one for the wires, one for the repeated tests and one for the readout. We will choose the test energies and the size parameters after analyzing the cylinders.

\paragraph{Wires.}
To realize the growing penalty scale $\lambda$ in~\eqref{eq:penalty-scale}, we will repeat each constraint test using bounded-strength interactions. Attaching all repetitions involving a logical wire to a single physical spin would make its degree grow with the circuit size.

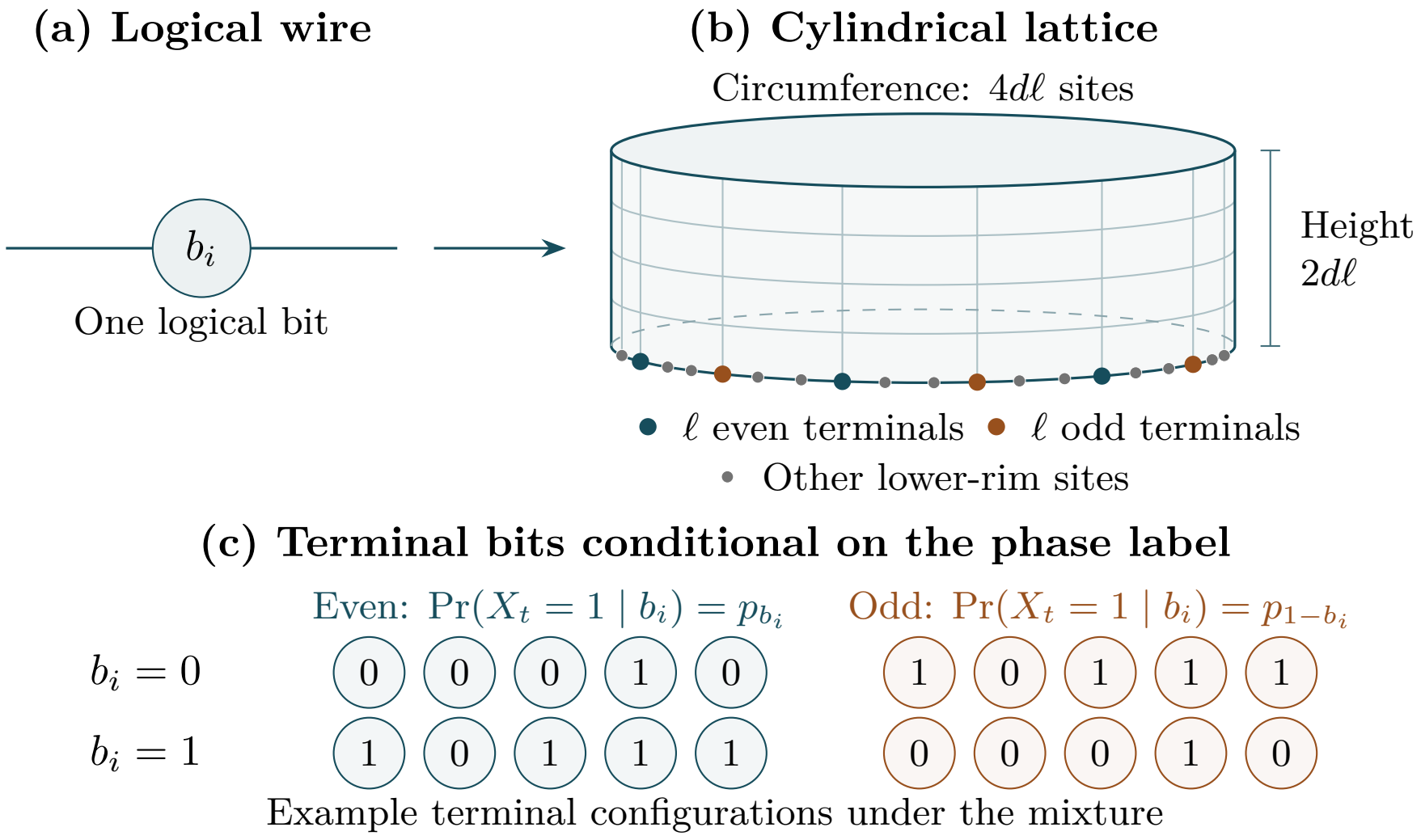
\begin{figure}[ht]
\centering
\begin{tikzpicture}[font=\small,>=Stealth,
  gridline/.style={ink!35,thin},
  ordinary/.style={circle,draw=white,line width=.2pt,fill=black!55,inner sep=0pt,minimum size=2.8pt},
  even/.style={circle,fill=ink,inner sep=0pt,minimum size=4pt},
  odd/.style={circle,fill=warm,inner sep=0pt,minimum size=4pt}]
\node[font=\bfseries\small] at (1.8,3.08) {(a) Logical wire};
\node[font=\bfseries\small] at (7.7,3.08) {(b) Cylindrical lattice};
\draw[ink,semithick] (.2,1.30)--(3.4,1.30);
\node[circle,draw=ink,fill=ink!8,minimum size=8mm] at (1.8,1.30) {$b_i$};
\node[font=\footnotesize] at (1.8,.68) {One logical bit};
\draw[->,ink,semithick] (3.70,1.30)--(4.78,1.30);
% Cylinder: simplified visible lattice on the front face.
\fill[ink!4] (5.15,2.10)--(5.15,.50)
 arc[start angle=180,end angle=360,x radius=2.55,y radius=.30]
 --(10.25,2.10)--cycle;
\foreach \ang in {195,205,230,255,280,305,330,345}{
  \draw[gridline] ({7.7+2.55*cos(\ang)},{.50+.30*sin(\ang)})
      --({7.7+2.55*cos(\ang)},{2.10+.30*sin(\ang)});
}
\foreach \y in {.9,1.3,1.7}{
  \draw[gridline] (5.15,\y) arc[start angle=180,end angle=360,x radius=2.55,y radius=.30];
}
\draw[ink,semithick] (5.15,.50)--(5.15,2.10)
 (10.25,.50)--(10.25,2.10);
\draw[ink!50,dashed] (5.15,.50) arc[start angle=180,end angle=0,x radius=2.55,y radius=.30];
\draw[ink,semithick] (5.15,.50) arc[start angle=180,end angle=360,x radius=2.55,y radius=.30];
\draw[ink,fill=ink!7,semithick] (7.7,2.10) ellipse[x radius=2.55,y radius=.30];
\node[font=\footnotesize] at (7.7,2.62) {Circumference: $4d\ell$ sites};
\draw[ink!80,thin] (10.54,.50)--(10.54,2.10);
\draw[ink!80,thin] (10.46,.50)--(10.62,.50) (10.46,2.10)--(10.62,2.10);
\node[anchor=west,font=\footnotesize,align=left] at (10.65,1.30) {Height\\$2d\ell$};
% Small gray dots are unreserved sites on the lower rim.
\foreach \ang in {195,215,222,238,247,263,272,288,297,313,322,338,345}{
  \node[ordinary] at ({7.7+2.55*cos(\ang)},{.50+.30*sin(\ang)}) {};
}
\foreach \ang in {205,255,305}{
  \node[even] at ({7.7+2.55*cos(\ang)},{.50+.30*sin(\ang)}) {};
}
\foreach \ang in {230,280,330}{
  \node[odd] at ({7.7+2.55*cos(\ang)},{.50+.30*sin(\ang)}) {};
}
\node[even] at (5.45,-.16) {};
\node[anchor=west,font=\footnotesize] at (5.60,-.16) {$\ell$ even terminals};
\node[odd] at (8.30,-.16) {};
\node[anchor=west,font=\footnotesize] at (8.45,-.16) {$\ell$ odd terminals};
\node[ordinary] at (6.10,-.57) {};
\node[anchor=west,font=\footnotesize] at (6.25,-.57) {Other lower-rim sites};

% A phase label determines the conditional Bernoulli parameters of the terminals.
\node[font=\bfseries\small] at (6,-1.13) {(c) Terminal bits conditional on the phase label};
\node[font=\footnotesize,text=ink] at (4.65,-1.65) {Even: $\Pr(X_t=1\mid b_i)=p_{b_i}$};
\node[font=\footnotesize,text=warm] at (9.15,-1.65) {Odd: $\Pr(X_t=1\mid b_i)=p_{1-b_i}$};
\node[anchor=west,font=\small] at (.75,-2.17) {$b_i=0$};
\node[anchor=west,font=\small] at (.75,-2.83) {$b_i=1$};
\foreach \k/\v/\u in {0/0/1,1/0/0,2/0/1,3/1/1,4/0/1}{
  \node[circle,draw=ink,fill=ink!5,minimum size=5.8mm,inner sep=0pt,font=\footnotesize] at ({3.17+.74*\k},-2.17) {$\v$};
  \node[circle,draw=ink,fill=ink!5,minimum size=5.8mm,inner sep=0pt,font=\footnotesize] at ({3.17+.74*\k},-2.83) {$\u$};
}
\foreach \k/\v/\u in {0/1/0,1/0/0,2/1/0,3/1/1,4/1/0}{
  \node[circle,draw=warm,fill=warm!5,minimum size=5.8mm,inner sep=0pt,font=\footnotesize] at ({7.67+.74*\k},-2.17) {$\v$};
  \node[circle,draw=warm,fill=warm!5,minimum size=5.8mm,inner sep=0pt,font=\footnotesize] at ({7.67+.74*\k},-2.83) {$\u$};
}
\node[font=\footnotesize] at (6,-3.34) {Example terminal configurations under the mixture};
\end{tikzpicture}
\caption{Each logical wire $b_i$ has its own cylinder. Of the $4d\ell$ sites on the lower rim, $\ell$ of each parity serve as terminals. Panel (c) previews the mixture model of Section~\ref{sec:terminal-laws}. For a terminal bit $X_t$, the probabilities shown use constants $p_0<1/2<p_1$. The bit strings are illustrative samples.}
\label{fig:cylinder-parameters}
\end{figure}

To avoid this, we represent each logical wire by a cylindrical lattice whose two checkerboard phases encode the two bit values. Its boundary provides many distinct terminals for the tests. To see how the phase represents a bit $b\in\{0,1\}$, color the lattice like a checkerboard and call the two classes of sites even and odd. In phase $b$, even terminals tend to take value $b$ and odd terminals tend to take value $1-b$. We use the cylinder and terminal spacing of Goldberg, Jerrum and McQuillan~\cite[Proposition~5]{gjm}, with circumference $4d\ell$, height $2d\ell$, and $\ell$ sites of each parity on the lower rim reserved as \emph{terminals} for tests and readout (Figure~\ref{fig:cylinder-parameters}). Along the lower rim, consecutive terminals alternate in parity and are separated by $2d-1$ and $2d+1$ edges in turn. The parameter $\ell$ sets the number of available terminals, while $d$ controls the accuracy of the approximation below.

On the cylinder $C=(V_C,E_C)$, use physical bits $x_i\in\{0,1\}$. The Hamiltonian and its unnormalized Gibbs weight at inverse temperature one are
\[
 \begin{aligned}
 H_{\mathrm{cyl}}(x)&=16\sum_{ij\in E_C}x_ix_j-16\sum_{i\in V_C}x_i,\\
 e^{-H_{\mathrm{cyl}}(x)}&=\prod_{ij\in E_C}e^{-16x_ix_j}\prod_{i\in V_C}e^{16x_i}.
 \end{aligned}
\]

\begin{figure}[!ht]
\centering
\begin{tikzpicture}[font=\small,>=Stealth,wire/.style={semithick,ink},
 test/.style={draw=ink,rounded corners=2pt,fill=ink!4,minimum height=8mm,minimum width=24mm},
 repeatwire/.style={wire,dash pattern=on 3pt off 1.7pt,preaction={draw=white,solid,line width=3pt}}]
\node[anchor=west,font=\small\bfseries] at (0,5.65) {(a) Logical circuit};
\draw[wire] (2.5,5.02) node[left] {$b_1$}--(4.1,5.02)
 (2.5,4.46) node[left] {$b_2$}--(4.1,4.46);
\draw[wire,fill=ink!4] (4.1,4.18)--(5,4.18) arc(-90:90:.56)--(4.1,5.3)--cycle;
\node at (4.74,4.74) {AND};
\draw[wire,->] (5.56,4.74)--node[above] {$b_3$} (8.55,4.74);
\node[test,minimum width=15mm] at (9.3,4.74) {NOT};
\draw[wire,->] (10.05,4.74)--(12,4.74) node[right] {$b_4=A$};
\draw[black!20] (0,3.94)--(14.9,3.94);
\node[anchor=west,font=\small\bfseries] at (0,3.54) {(b) Physical implementation};
\draw[wire] (7.3,3.54)--(8.1,3.54) node[right,font=\footnotesize] {Repetition 1};
\draw[repeatwire] (10.8,3.54)--(11.6,3.54) node[right,font=\footnotesize] {Repetition 2};
\foreach \x/\i in {1.5/1,4.35/2,7.35/3,12/4}{
\begin{scope}[shift={(\x,0)}]
\draw[wire,fill=ink!3] (-1.2,2.91)--(-1.2,1.98) arc(180:360:1.2 and .18)--(1.2,2.91)--cycle;
\draw[wire,fill=ink!9] (0,2.91) ellipse (1.2 and .18);
\node at (0,2.37) {$x^{(\i)}$};
\end{scope}}
\foreach \x/\y/\dest in {1.15/1.81/.85,4/1.81/1.7,6.45/1.86/2.55,7.65/1.81/7.1,11.1/1.86/8.45}{
\draw[wire] (\x,\y)--(\dest,.33);}
\foreach \x/\y/\dest in {1.85/1.81/3.95,4.7/1.81/4.8,7.05/1.81/5.65,8.25/1.86/9.85,11.55/1.81/11.2}{
\draw[repeatwire] (\x,\y)--(\dest,.33);}
\foreach \x/\y/\dest in {12/1.8/12.65,12.45/1.81/13.45,12.9/1.86/14.25}{
\draw[wire] (\x,\y)--(\dest,.33);}
\foreach \x/\y in {1.15/1.81,1.85/1.81,4/1.81,4.7/1.81,6.45/1.86,7.05/1.81,7.65/1.81,8.25/1.86,11.1/1.86,11.55/1.81,12/1.8,12.45/1.81,12.9/1.86}{
\fill[ink] (\x,\y) circle (2.3pt);}
\foreach \x/\a/\k in {1.7/1/1,4.8/1/2,7.775/2/1,10.525/2/2}{
\node[test] at (\x,-.07) {$H_{f^{(\a)}}(\tau_{\a,\k})$};}
\node at (3.25,-.88) {AND tests};
\node at (9.15,-.88) {NOT tests};
\node[test] at (13.45,-.07) {$\operatorname{Maj}(\tau_R)$};
\draw[wire] (13.45,-.47)--(13.45,-.87);
\node[draw=ink,circle,fill=ink!10,inner sep=2pt] at (13.45,-1.22) {$y_{\mathrm{read}}$};
\node[anchor=east,font=\footnotesize] at (13,-1.22) {Readout bit};
\end{tikzpicture}
\caption{The three terms of~\eqref{eq:physical-cylinders} for a circuit fragment. The AND and NOT tests share wire $b_3$ but use distinct even terminals on cylinder~3. Each tuple $\tau_{a,k}$ contains one bit from each participating cylinder. The answer cylinder supplies separate terminals $\tau_R$ (three shown) for the majority. A disagreement with the single readout bit $y_{\mathrm{read}}$ costs 16 units of energy.}
\label{fig:terminal-test}
\end{figure}
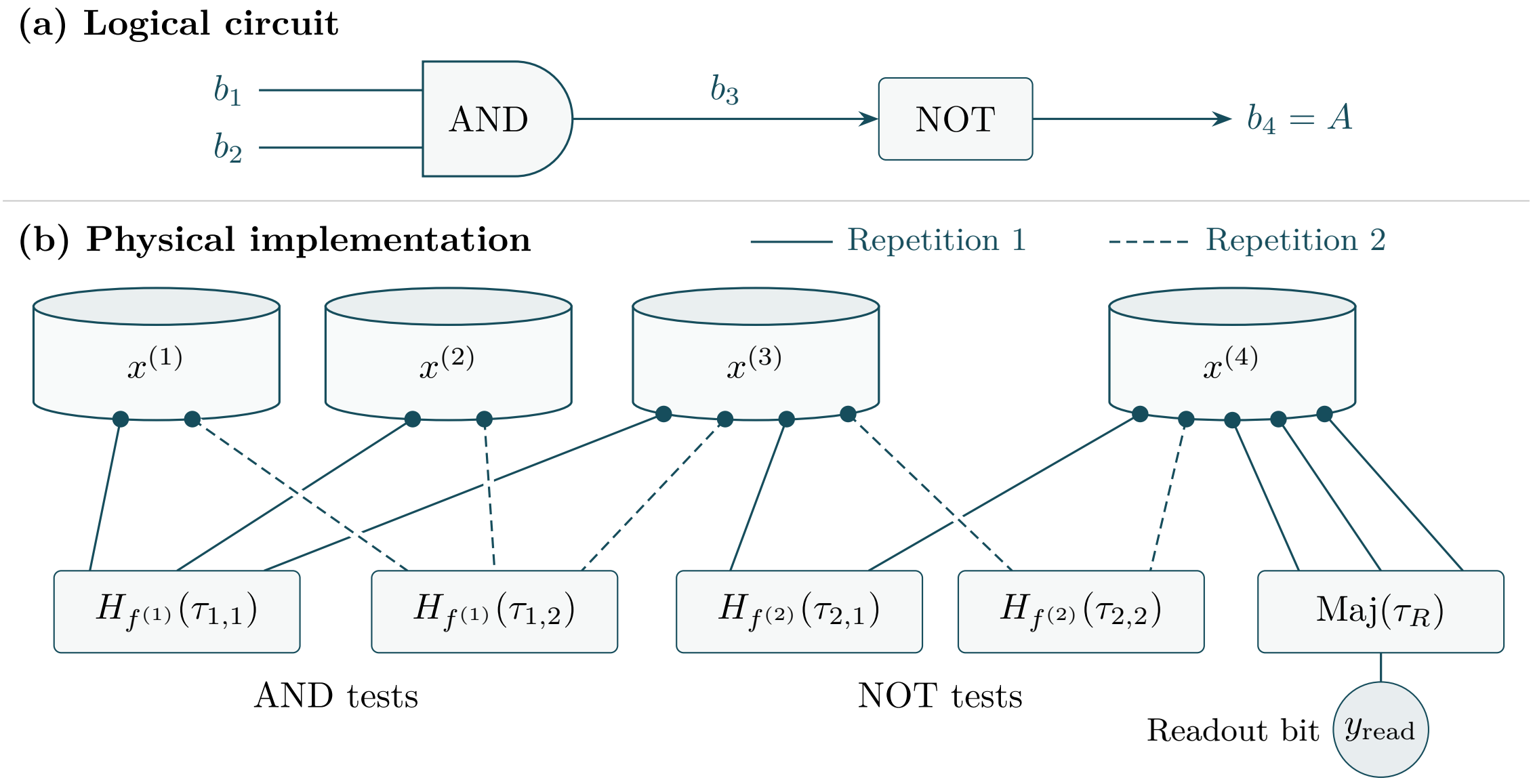

\paragraph{Repeated tests.}
Recall that each test in~\eqref{eq:ideal} checks a gate constraint or the selection constraint. After substituting constants and identifying repeated arguments, a test involves $h\le3$ distinct logical wire bits $\mathbf b$. Write $f:\{0,1\}^h\to\{0,1\}$ for its satisfaction indicator. For instance, the AND gate in Figure~\ref{fig:terminal-test}(a) passes exactly when $b_3=b_1\land b_2$. The NOT gate then checks $b_4=1-b_3$, where $b_4$ is the answer bit $A$.

Write $x=(x^{(1)},\ldots,x^{(n)})$ for the cylinder configurations. Each test $f$ has a local energy $H_f:\{0,1\}^h\to\mathbb R$. For each of the $m$ tests, indexed by $a$ with indicator $f^{(a)}$, we repeat the test $L$ times. The tuple $\tau_{a,k}$ for repetition $k$ contains one fresh even terminal bit from each participating cylinder, as in Figure~\ref{fig:terminal-test}(b).

\paragraph{Readout.}
On the answer cylinder reserve a set $R$ of $K$ additional even terminals, where $K$ is odd. Both $\tau_R=x|_R$ and $\tau_{a,k}$ are restrictions of $x$ to the corresponding terminals. Add a single physical bit $y_{\mathrm{read}}$ at a new site and penalize disagreement with the majority of $\tau_R$. This site serves as the designated site $j$ in Proposition~\ref{prop:field}. Before rounding, the physical Hamiltonian on all these bits is
\begin{equation}\label{eq:physical-cylinders}
 H_{\mathrm{phys}}(x,y_{\mathrm{read}})=
 \underbrace{\sum_{i=1}^n H_{\mathrm{cyl}}(x^{(i)})}_{\text{wires}}
 +\underbrace{\sum_{a=1}^m\sum_{k=1}^L H_{f^{(a)}}(\tau_{a,k})}_{\text{repeated tests}}
 +\underbrace{16\,\ind[y_{\mathrm{read}}\ne\operatorname{Maj}(\tau_R)]}_{\text{readout}}.
\end{equation}
Each wire uses at most $mL$ test terminals, so $\ell=mL+K$ suffices. We determine the spacing parameter $d$ in Section~\ref{sec:terminal-laws}, the test energies $H_f$ in Section~\ref{sec:test-design}, and the repetition count $L$ and readout size $K$ in Section~\ref{sec:repeated-tests}.

\subsubsection{Terminal distributions of the cylinders}\label{sec:terminal-laws}
We begin the analysis of~\eqref{eq:physical-cylinders} with the wire terms alone. Since the other two terms couple to the cylinders only through their terminals, it suffices to determine the joint law of those bits.
For one cylinder, write $x$ for its configuration and $T$ for its $2\ell$ terminals. Write $X_T$ for the random terminal bits and $\tau$ for a realization. The actual terminal law on one cylinder is the marginal
\[
 \rho_C(\tau)=\Pr_C(X_T=\tau)=\frac{1}{Z_C}\sum_{x:\,x|_T=\tau}e^{-H_{\mathrm{cyl}}(x)},
 \qquad \tau\in\{0,1\}^T,
\]
where $Z_C$ sums the weights of all configurations on $C$.

We define a phase-mixture distribution by first choosing a phase label $b\in\{0,1\}$ uniformly at random, representing the logical bit of the corresponding wire. Conditional on $b$, the terminal bits $X_t$ are independent. We now quantify the checkerboard picture described above by specifying the probability that each terminal takes value one. Let $\pi(t)$ be the parity of terminal $t$. For fixed constants $0<p_0<1/2<p_1<1$ determined by the cylinder model, these conditional probabilities are
\[
 q_{b,t}=\Pr_{\mathrm{mix}}(X_t=1\mid b)=
 \begin{cases}p_b & \pi(t)=0,\\ p_{1-b} & \pi(t)=1.\end{cases}
\]
As illustrated in Figure~\ref{fig:cylinder-parameters}(c), each even terminal agrees with $b$ with probability greater than $1/2$, whereas each odd terminal agrees with $1-b$ with probability greater than $1/2$.

Averaging the conditional product distribution over the two possible labels gives
\[
 \rho_{C,\mathrm{mix}}(\tau)=\frac12\sum_{b=0}^1
 \prod_{t\in T}q_{b,t}^{\tau_t}(1-q_{b,t})^{1-\tau_t}.
\]
Before attaching any tests, the $n$ cylinders are independent in both models. For $\boldsymbol\tau=(\tau^{(1)},\ldots,\tau^{(n)})$ write
\[
 \rho(\boldsymbol\tau)=\prod_{i=1}^n\rho_C(\tau^{(i)}),\qquad
 \rho_{\mathrm{mix}}(\boldsymbol\tau)=\prod_{i=1}^n\rho_{C,\mathrm{mix}}(\tau^{(i)}).
\]
Under $\rho_{\mathrm{mix}}$, terminals on the same cylinder are independent given their common phase label but are generally correlated after averaging over that label. Before we attach any tests, the $n$ phase labels are independent and uniform, so every logical assignment $w$ has probability $2^{-n}$. We use these labels only in the analysis. They introduce no additional physical spins.

Reweighting can amplify additive errors on rare configurations, so we need a relative bound.

\begin{lemma}[Relative accuracy of terminal distributions]\label{lem:terminal-accuracy}
For $n$ independent cylinders, each with $2\ell$ reserved terminals, and $0<\alpha\le1/2$, one can choose $d=O(\ell+\log(1/\alpha))$ so that the actual joint terminal law $\rho$ and the joint mixture distribution $\rho_{\mathrm{mix}}$ satisfy, for every joint terminal configuration $\boldsymbol\tau$,
\[
 e^{-2n\alpha}\le\frac{\rho(\boldsymbol\tau)}{\rho_{\mathrm{mix}}(\boldsymbol\tau)}\le e^{2n\alpha}.
\]
The same multiplicative bounds hold for unnormalized weights after multiplying by common nonnegative factors and summing over configurations.
The cylinders have bounded degree and fixed local interaction strengths and can be constructed in time polynomial in $n,\ell$ and $\log(1/\alpha)$. The constants $p_0,p_1$ can be approximated to additive error $\epsilon$ in time polynomial in $1/\epsilon$.
\end{lemma}
Appendix~\ref{app:cylinder} proves the lemma using Proposition~5 of~\cite{gjm}.
For our construction take $\alpha=10^{-5}/(n+1)$.

\subsubsection{Designing the local test interactions}\label{sec:test-design}
We now choose $H_f$ for a single repetition of a test on $h$ logical bits.
We want each test to favor logical assignments that satisfy its constraint. For a fixed $\xi>0$, the test should multiply the unnormalized Gibbs weight of a logical assignment by $1+\xi$ if the constraint is satisfied and by $1$ otherwise.

Let $X$ denote the $h$ even terminal bits used in this repetition and $\tau$ a realization of $X$. Recall from Section~\ref{sec:terminal-laws} that under the phase-mixture distribution $\rho_{\mathrm{mix}}$, these bits are conditionally independent given their phase labels $\mathbf b=(b_1,\ldots,b_h)$, with
\[
  \Pr_{\mathrm{mix}}(X_i=1\mid\mathbf b)=p_{b_i},
  \qquad 0<p_0<1/2<p_1<1.
\]
Thus each $X_i$ is a noisy copy of its phase label $b_i$ (Figure~\ref{fig:cylinder-parameters}(c)). We seek a positive weight function $B_f$ on terminal configurations. We call the table of its $2^h$ values the \emph{weight table} for $f$. At $\beta=1$ the corresponding test energy is given by
\[
 B_f:\{0,1\}^h\longrightarrow\mathbb R_{>0},
 \qquad H_f(\tau)=-\log B_f(\tau).
\]
Summing over the terminal bits at fixed labels $\mathbf b$ gives the effective factor $\E[B_f(X)\mid\mathbf b]$.

For the AND gate in Figure~\ref{fig:terminal-test}, for example, our target is
\[
 \E[B_f(X)\mid\mathbf b]=1+\xi\,\ind[b_3=b_1\land b_2].
\]
Let $P_{bu}$ be the probability that an even terminal has value $u$ given label $b$ under the mixture distribution. The next lemma constructs a weight table that compensates for this noise.
\begin{lemma}[Noisy tests]\label{lem:noisy}
There is a fixed rational $\xi>0$ such that every test admits a weight table $B_f$ with values in $[3/4,5/4]$ and conditional expectation $1+\xi f$ given the phase labels.
\end{lemma}
\begin{proof}
Write $\mathbf b$ for the $h$ phase labels and $X$ for the corresponding even terminal bits. The rows of $P$ index phase labels and the columns index observed bits. Under the mixture distribution,
\[
 P=\begin{pmatrix}1-p_0&p_0\\1-p_1&p_1\end{pmatrix},\qquad
 \E[B_f(X)\mid\mathbf b]=\sum_{\tau\in\{0,1\}^h} B_f(\tau)\prod_{i=1}^h P_{b_i\tau_i}
 =(P^{\otimes h}B_f)(\mathbf b).
\]
Viewing $B_f$ and $f$ as columns of length $2^h$, we therefore solve
\[
 P^{\otimes h}B_f=\mathbf 1+\xi f,\qquad
 B_f=\mathbf 1+\xi(P^{-1})^{\otimes h}f.
\]
Indeed, $\det P=p_1-p_0>0$ and $P\mathbf 1=\mathbf 1$. In coordinates, the weight assigned to a terminal configuration $\tau$ is
\[
 B_f(\tau)=1+\xi\sum_{\mathbf b\in\{0,1\}^h}
 f(\mathbf b)\prod_{i=1}^h(P^{-1})_{\tau_i b_i}.
\]
Since $h\le3$, only finitely many sums occur as $h$, $f$ and $\tau$ vary. We can therefore choose a fixed rational $\xi>0$ small enough that $|B_f(\tau)-1|\le1/4$ in every case.
\end{proof}

Appendix~\ref{app:cylinder} shows that the resulting test energies $-\log B_f$ can be approximated efficiently to the precision required by the reduction.

\subsubsection{Effective Hamiltonian and single-site readout}\label{sec:repeated-tests}
We now combine the tests of Lemma~\ref{lem:noisy} to reproduce the logical weights of Section~\ref{sec:encoding} and read the answer from one physical bit.

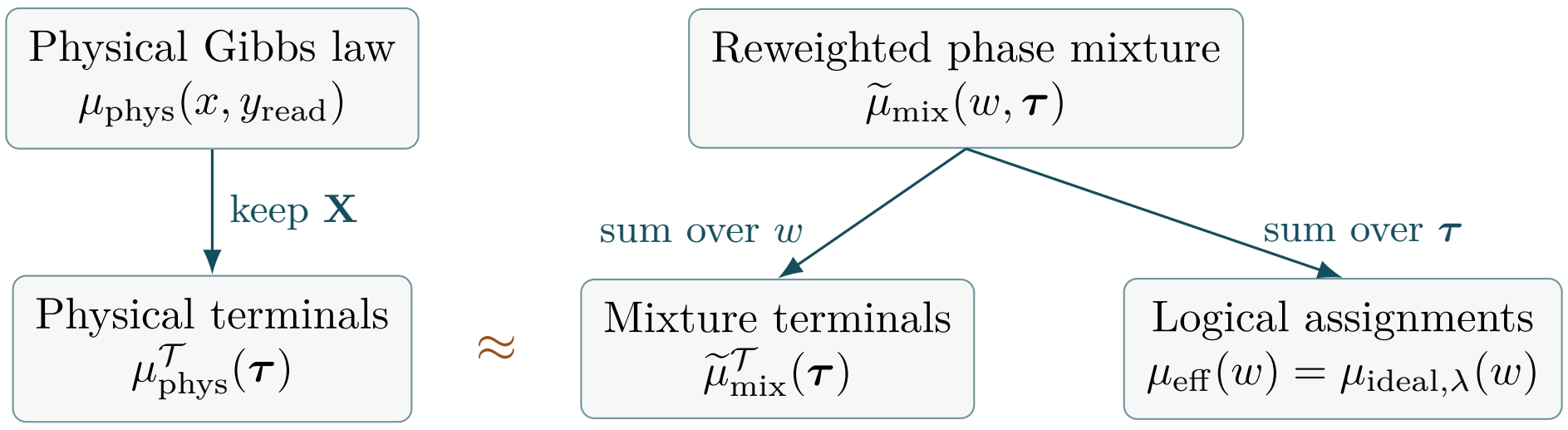
\begin{figure}[htbp]
\centering
\begin{tikzpicture}[font=\small,box/.style={rounded corners=3pt,draw=ink!60,fill=ink!4,align=center,inner sep=5pt},marg/.style={-{Latex},ink,semithick}]
\node[box] (phys) at (0,0) {Physical Gibbs law\\$\mu_{\mathrm{phys}}(x,y_{\mathrm{read}})$};
\node[box] (joint) at (6,0) {Reweighted phase mixture\\$\widetilde\mu_{\mathrm{mix}}(w,\boldsymbol\tau)$};
\node[box] (pt) at (0,-2.15) {Physical terminals\\$\mu_{\mathrm{phys}}^{\mathcal T}(\boldsymbol\tau)$};
\node[box] (mt) at (4.5,-2.15) {Mixture terminals\\$\widetilde\mu_{\mathrm{mix}}^{\mathcal T}(\boldsymbol\tau)$};
\node[box] (eff) at (9,-2.15) {Logical assignments\\$\mu_{\mathrm{eff}}(w)=\mu_{\mathrm{ideal},\lambda}(w)$};
\draw[marg] (phys) -- node[right,font=\footnotesize] {keep $\mathbf X$} (pt);
\draw[marg] (joint.south) -- node[pos=.65,xshift=-5pt,left,font=\footnotesize] {sum over $w$} (mt.north);
\draw[marg] (joint.south) -- node[pos=.65,xshift=8pt,right,font=\footnotesize] {sum over $\boldsymbol\tau$} (eff.north);
\path (pt.east) -- node[warm,font=\large] {$\approx$} (mt.west);
\end{tikzpicture}
\caption{Gibbs laws before rounding. Each arrow denotes exact marginalization. The two terminal marginals agree up to a pointwise factor of $e^{\pm4n\alpha}$. The phase labels $w$ appear only in the mixture analysis.}
\label{fig:phase-marginals}
\end{figure}

\paragraph{Relation to the ideal Hamiltonian.}
Our goal is to relate the physical interactions in~\eqref{eq:physical-cylinders} to the number $H_{\mathrm{ideal}}(w)$ of violations in a logical assignment $w$. We first derive the terminal distribution of the physical model exactly, before rounding. We then use the phase-mixture approximation to obtain an effective Hamiltonian $H_{\mathrm{eff}}$ on the logical assignments. Figure~\ref{fig:phase-marginals} shows how the two models are related through their terminal distributions.

Let $\mathcal T$ be the set of terminals across all cylinders and write $\mathbf X$ for their joint configuration, with realization $\boldsymbol\tau=x|_{\mathcal T}$. Write $X_{a,k}$, $X_R$ and $Y_{\mathrm{read}}$ for the random variables corresponding to $\tau_{a,k}$, $\tau_R$ and $y_{\mathrm{read}}$, respectively. At $\beta=1$, summing over the nonterminal spins and the readout bit gives
\[
\begin{aligned}
 \Pr_{\mathrm{phys}}(\mathbf X=\boldsymbol\tau)
 &\propto \sum_{x:\,x|_{\mathcal T}=\boldsymbol\tau}
 \sum_{y_{\mathrm{read}}} e^{-H_{\mathrm{phys}}(x,y_{\mathrm{read}})}\\
 &\propto \rho(\boldsymbol\tau)
 \prod_{a=1}^{m}\prod_{k=1}^{L}B_{f^{(a)}}(\tau_{a,k}).
\end{aligned}
\]
The cylinder energies give the terminal law $\rho$ of the uncoupled cylinders up to a common normalization factor. Each test contributes its weight $B_{f^{(a)}}(\tau_{a,k})$ because its terminals are fixed. Exactly one value of $y_{\mathrm{read}}$ agrees with the majority of $\tau_R$, so summing over this bit contributes the same factor $1+e^{-16}$ for every $\boldsymbol\tau$.

Replacing $\rho$ by $\rho_{\mathrm{mix}}$ gives the terminal marginal of the following joint law on phase labels and terminals,
\[
 \widetilde\mu_{\mathrm{mix}}(w,\boldsymbol\tau)
 \propto 2^{-n}\Pr_{\mathrm{mix}}(\mathbf X=\boldsymbol\tau\mid\mathbf b=w)
 \prod_{a=1}^{m}\prod_{k=1}^{L}B_{f^{(a)}}(\tau_{a,k}).
\]
Summing over $w$ recovers the reweighted terminal law because the phase labels are initially uniform. By Lemma~\ref{lem:terminal-accuracy}, the unnormalized terminal weights and their normalizing constants each change by at most a factor of $e^{\pm2n\alpha}$. Thus the normalized terminal marginals in Figure~\ref{fig:phase-marginals} differ by at most a factor of $e^{\pm4n\alpha}$.

Summing instead over $\boldsymbol\tau$ gives the law of the logical assignment. In the mixture model, we can fix the phase labels $\mathbf b=w$ and average the test weights over the remaining terminal fluctuations. This gives the effective Gibbs weight of $w$,
\[
\begin{aligned}
 e^{-H_{\mathrm{eff}}(w)}
 &:=\sum_{\boldsymbol\tau}
 \Pr_{\mathrm{mix}}(\mathbf X=\boldsymbol\tau\mid\mathbf b=w)
 \prod_{a=1}^{m}\prod_{k=1}^{L}B_{f^{(a)}}(\tau_{a,k})\\
 &=\mathbb E_{\mathrm{mix}}\!\left[
 \prod_{a=1}^{m}\prod_{k=1}^{L}B_{f^{(a)}}(X_{a,k})
 \,\middle|\,\mathbf b=w\right].
\end{aligned}
\]
Since the labels have a uniform prior, their reweighted probabilities are proportional to $e^{-H_{\mathrm{eff}}(w)}$. We show below that in the mixture model
\begin{equation}\label{eq:effective-ideal}
 \boxed{H_{\mathrm{eff}}(w)=L\log(1+\xi)\,H_{\mathrm{ideal}}(w)-Lm\log(1+\xi).}
\end{equation}
The last term is independent of $w$, so the resulting Gibbs law has exactly the penalty scale $\lambda=L\log(1+\xi)$ of Lemma~\ref{lem:thermal}. The next lemma bounds the readout error for the actual cylinders after rounding.

\begin{lemma}[Single-site readout with bounded local interactions]\label{lem:local-readout}
For a postselected circuit amplified to conditional error at most $10^{-5}$, there are choices of $L=O(n+1)$ and a fixed odd $K$ for which the following holds. With cylinders as in Lemma~\ref{lem:terminal-accuracy}, the Hamiltonian~\eqref{eq:physical-cylinders} can be constructed in deterministic polynomial time with the test energies rounded to dyadic values to total error at most $10^{-5}$. The resulting model has bounded degree and bounded-strength interactions of constant arity. At $\beta=1$, its Gibbs law satisfies
\[
 \begin{aligned}
 \Pr(Y_{\mathrm{read}}=1)&\ge 0.998 &&\text{on YES inputs},\\
 \Pr(Y_{\mathrm{read}}=1)&\le 0.002 &&\text{on NO inputs}.
 \end{aligned}
\]
\end{lemma}
\begin{proof}
\proofstep{Analysis of the logical weights.}
Write $f^{(a)}(w)$ for the result of applying test $a$ to the wires it uses in $w$. Conditional on $\mathbf b=w$, the terminal bits are independent under the mixture distribution. Since all test repetitions use disjoint sets of terminals, Lemma~\ref{lem:noisy} gives
\[
\begin{aligned}
 e^{-H_{\mathrm{eff}}(w)}
 &=\mathbb E_{\mathrm{mix}}\!\left[\prod_{a=1}^m\prod_{k=1}^L
 B_{f^{(a)}}(X_{a,k})\,\middle|\,\mathbf b=w\right]\\
 &=\prod_{a=1}^m\prod_{k=1}^L
 \mathbb E_{\mathrm{mix}}\!\left[B_{f^{(a)}}(X_{a,k})\mid\mathbf b=w\right]\\
 &=\prod_{a=1}^m\bigl(1+\xi f^{(a)}(w)\bigr)^L
 =(1+\xi)^{L(m-v(w))}.
\end{aligned}
\]
The last equality counts the $m-v(w)$ passing tests. Taking the negative logarithm gives~\eqref{eq:effective-ideal}, since $v(w)=H_{\mathrm{ideal}}(w)$.

\proofstep{Choosing the repetition count.}
Each violation reduces the relative weight by a factor $(1+\xi)^{-1}$ per repetition. Since $\xi>0$ is fixed, we may take
\[
 L=\left\lceil\frac{n\log 2+6\log 10}{\log(1+\xi)}\right\rceil=O(n+1).
\]
With $\lambda=L\log(1+\xi)$, this gives
\[
 2^n e^{-\lambda}=2^n(1+\xi)^{-L}\le10^{-6}.
\]
By Lemma~\ref{lem:thermal}, the answer probability therefore differs from the postselected acceptance probability by at most $10^{-6}/N_{\mathrm{sel}}$.

\proofstep{Readout under the mixture distribution.}
Given $\mathbf b=w$, the reserved terminal bits remain independent after reweighting because no test uses them and summing over $Y_{\mathrm{read}}$ gives a constant. Each agrees with the answer bit $A(w)$ with probability at least $1/2+\kappa$, where $\kappa=\min(1/2-p_0,p_1-1/2)$. Choose a fixed odd $K$ large enough that Hoeffding's inequality gives
\[
 \Pr_{\mathrm{mix}}\bigl(\operatorname{Maj}(X_R)\ne A(w)\mid\mathbf b=w\bigr)
 \le e^{-2K\kappa^2}<10^{-5}.
\]
For fixed $X_R$, the readout term in~\eqref{eq:physical-cylinders} assigns weights $1$ and $e^{-16}$ to agreement and disagreement with the majority, respectively. Hence
\[
 \Pr\bigl(Y_{\mathrm{read}}\ne\operatorname{Maj}(X_R)\mid X_R\bigr)
 =\frac{e^{-16}}{1+e^{-16}}<e^{-16}.
\]

\proofstep{Error for the physical model.}
In~\eqref{eq:physical-cylinders}, round the tables $-\log B_f$ with total energy error $\eta_{\mathrm{round}}\le10^{-5}$. Appendix~\ref{app:cylinder} shows that approximating $p_0,p_1$ to accuracy of order $\eta_{\mathrm{round}}/(mL+1)$ suffices for this step in polynomial time.

By Lemma~\ref{lem:terminal-accuracy}, both the weight of an incorrect readout and the partition sum change by factors in $[e^{-2n\alpha},e^{2n\alpha}]$ when the mixture distribution is replaced by the actual terminal distribution. Rounding changes each of these sums by a further factor between $e^{-\eta_{\mathrm{round}}}$ and $e^{\eta_{\mathrm{round}}}$. Thus the error probability can increase relative to the reweighted mixture model by at most a factor
\[
 \frac{e^{2n\alpha+\eta_{\mathrm{round}}}}{e^{-2n\alpha-\eta_{\mathrm{round}}}}=e^{4n\alpha+2\eta_{\mathrm{round}}}.
\]
Applying this factor to the union bound for the four sources of error gives an unconditional error of at most
\begin{equation}\label{eq:fieldbase}
 e^{4n\alpha+2\eta_{\mathrm{round}}}\left(
 \underbrace{10^{-5}}_{\text{circuit}}+
 \underbrace{10^{-5}}_{\text{majority}}+
 \underbrace{e^{-16}}_{\text{bit flip}}+
 \underbrace{10^{-6}/N_{\mathrm{sel}}}_{\text{thermal leakage}}\right)<0.002.
\end{equation}
Each physical terminal participates in at most one external table. These tables have bounded entries after rounding and arity at most $\max(3,K+1)$. Since $\ell=mL+K$ is polynomial in the circuit size, Lemma~\ref{lem:terminal-accuracy} and the rounding procedure give the claimed bounds on degree and construction time.
\end{proof}

\subsubsection{Reduction to pairwise interactions}\label{sec:pairwise}
In the construction of Lemma~\ref{lem:local-readout}, the cylinder already uses only pair interactions and fields. A constraint table can involve three bits, however, and the majority readout involves $K+1$. We now replace these tables by pair interactions with auxiliary spins.

\begin{lemma}[Pairwise implementation]\label{lem:pair}
Let $\widehat H_{\mathrm{phys}}$ denote the Hamiltonian in~\eqref{eq:physical-cylinders} after rounding as in Lemma~\ref{lem:local-readout}. Write $\tilde x=(x,y_{\mathrm{read}})\in\{0,1\}^N$ for the full physical configuration and let $s=2\tilde x-\mathbf 1\in\{-1,+1\}^N$ be its spin representation. In deterministic polynomial time we can construct a pairwise Ising Hamiltonian
\[
 H_{\mathrm{pair}}(z)=-\sum_{ij\in E}J_{ij}z_i z_j-\sum_{i\in V}h_i z_i,
 \qquad z=(s,u)\in\{-1,+1\}^{N+N_{\mathrm{aux}}},
\]
where $u\in\{-1,+1\}^{N_{\mathrm{aux}}}$ is the vector of auxiliary spins introduced to implement the higher-order interactions. The decoding map $\pi(s,u)=(s+\mathbf 1)/2=\tilde x$ discards the auxiliary spins and converts the remaining spins back to bits. The model has bounded degree, bounded local strength and dyadic coefficients. At $\beta=1$, summing over $u$ recovers the original weights with log-weight error at most $0.01$. Specifically, there exists a constant $C>0$ independent of $\tilde x$ such that for every configuration $\tilde x$,
\[
 \sum_u e^{-H_{\mathrm{pair}}(s,u)}
 =C e^{\pm 0.01} e^{-\widehat H_{\mathrm{phys}}(\tilde x)}.
\]
\end{lemma}
We expand each local log weight in products of spins. Terms of degree one or two already represent fields or pair interactions. For higher degrees we use auxiliary spins whose sum reproduces the desired weight up to a common factor before rounding. Appendix~\ref{app:pairwise} gives the construction and proves Lemma~\ref{lem:pair}.

\begin{proof}[Proof of Proposition~\ref{prop:field}]
Lemma~\ref{lem:local-readout} gives readout error at most $0.002$. By Lemmas~\ref{lem:pair} and~\ref{lem:composition}, the pairwise implementation has error at most $0.002e^{0.02}<0.01$. Lemma~\ref{lem:membership} gives membership.
\end{proof}
\subsection{From single-site magnetization to two-spin agreement}\label{sec:field-removal}
In the proof of Proposition~\ref{prop:identity} (Section~\ref{sec:ground}), we used a single reference spin $t$ shared by all wires. Its degree could grow with the circuit. At fixed temperature we give each site a private reference spin instead.

Recall from Section~\ref{sec:effective-weights} that a decoding map assigns each configuration of the new model to a configuration of the original model. The effective weight of an original configuration $x$ is the sum of the unnormalized Gibbs weights of all new configurations that decode to $x$. We want this sum to agree with the original weight of $x$ up to a common factor independent of $x$ and a small multiplicative error.

\begin{lemma}[Removing external fields]\label{lem:remove-fields}\label{par:remove-fields}
Given a bounded-degree pairwise Ising Hamiltonian $H(x)$ with bounded local strength and explicitly encoded dyadic coefficients, one can construct in deterministic polynomial time a zero-field pairwise Hamiltonian
\[
 H_{\mathrm{zf}}(s,r,y)=-\sum_{ab\in E'}J'_{ab}z_a z_b,
 \qquad z=(s,r,y),
\]
with bounded degree, bounded local strength and dyadic couplings. Here $r_i$ is the private reference spin for $s_i$, and $y$ denotes auxiliary spins. At $\beta=1$, the decoding
\[
 x_i=s_i r_i,\qquad x_j=+1\iff s_j=r_j
\]
has log-weight error at most $0.01$.
\end{lemma}
\begin{proof}
\proofstep{Construction.} We construct $H_{\mathrm{zf}}$ in two steps. First, replace each original spin $x_i$ by a spin $s_i$ and its private reference spin $r_i$. Substituting $x_i=s_ir_i$ in $H$ gives the intermediate Hamiltonian $H'$,
\[
 \begin{aligned}
 H(x)&=-\sum_{ik\in E}J_{ik}x_ix_k-\sum_i h_ix_i,\\
 H'(s,r)&=-\sum_{ik\in E}J_{ik}s_ir_is_kr_k-\sum_i h_is_ir_i.
 \end{aligned}
\]
Each field has become a pair interaction, and each original edge now contributes a four-spin term.

Second, use Appendix~\ref{app:quartic} to replace each four-spin term by pair couplings among its four spins and one private auxiliary spin. This introduces no fields. Each original edge generates at most ten bounded couplings, so the degree and local strength remain bounded. As in Appendix~\ref{app:pairwise}, round the couplings to dyadic values in polynomial time with total absolute error at most $0.01$, then merge repeated edges to obtain $H_{\mathrm{zf}}$.

\proofstep{Analysis.} For each fixed $x$, every choice of $r$ determines a unique $s$ by $s_i=x_ir_i$. All $2^{|V|}$ such pairs have energy $H'(s,r)=H(x)$. In particular,
\[
 \Pr_{H}(x_j=+1)=\Pr_{H'}(s_j=r_j).
\]
Before rounding, summing over the auxiliary spins gives $e^{-H'(s,r)}$ times a constant independent of $(s,r)$ by Appendix~\ref{app:quartic}. Thus the total weight decoding to $x$ is proportional to $2^{|V|}e^{-H(x)}$. Rounding changes each weight by a factor in $[e^{-0.01},e^{0.01}]$. Summing over configurations that decode to the same $x$ preserves these bounds, giving the claimed log-weight error.
\end{proof}

\subsection{Unit interactions and amplification}\label{sec:proof-unit}
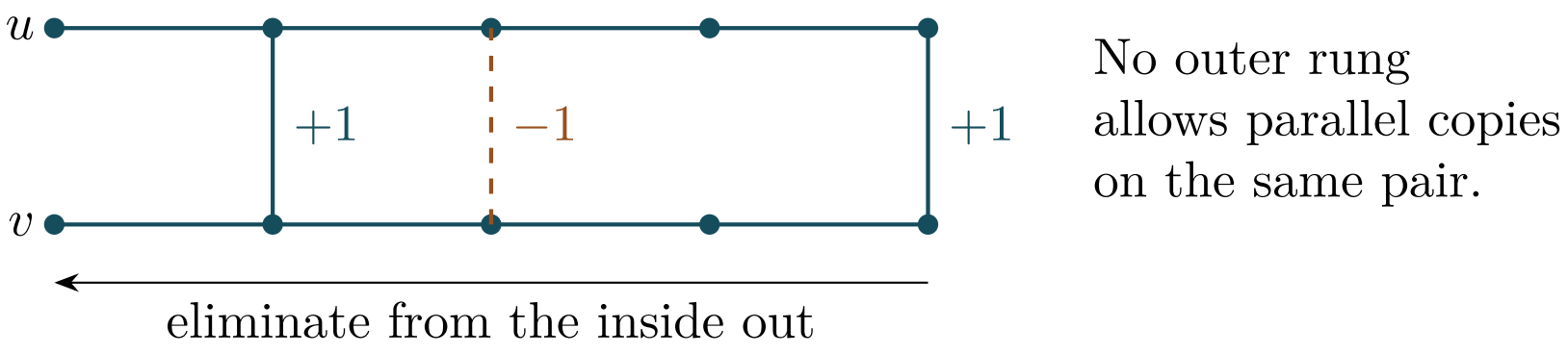
\begin{figure}[ht]
\centering
\begin{tikzpicture}[font=\small,>=Stealth]
\foreach \j in {0,1}{
\draw[ink,thick] (0,\j*1.35)--(6,\j*1.35);
\foreach \i in {0,...,4}{\fill[ink] (1.5*\i,\j*1.35) circle (2pt);}}
\draw[ink,thick](1.5,0)--node[right]{$+1$}(1.5,1.35);
\draw[warm,thick,dashed](3,0)--node[right]{$-1$}(3,1.35);
\draw[ink,thick](6,0)--node[right]{$+1$}(6,1.35);
\node[left] at (0,0) {$v$};\node[left] at (0,1.35) {$u$};
\draw[->] (6,-.4)--node[below]{eliminate from the inside out}(0,-.4);
\node[align=left,anchor=west] at (7,.7) {No outer rung\\allows parallel copies\\on the same pair.};
\end{tikzpicture}
\caption{An example ladder. The two rails carry positive unit couplings. Rungs may be positive, negative or absent.}\label{fig:ladder}
\end{figure}

\paragraph{Unit couplings from ladders.}
To replace the couplings of Lemma~\ref{lem:remove-fields} by signed unit couplings, omit zero edges and replace each edge of strength $c_e\ne0$ by $m_e=\lceil 2|c_e|\rceil$ parallel ladders sharing only their endpoints (Figure~\ref{fig:ladder}). Their effective couplings add, so each ladder targets $J=c_e/m_e\in[-1/2,1/2]$. For $N=\sum_e m_e$ ladders, set the tolerance per ladder to $\epsilon=0.01/(N+1)$.

Build each ladder from the inside out. Start with two unconnected spins ($z=0$). At the first step choose a rung $b\in\{-1,0,1\}$ between them, where $0$ omits the rung. At each subsequent step extend both rails by one $+1$ edge and choose a rung between the new endpoints. At every step the effective coupling updates to
\begin{equation}\label{eq:ladder}
 g_b(z)=b+T(z),\qquad T(z)=\atanh(\tanh^2(1)\tanh z).
\end{equation}

Choose the least length $\ell$ with $(3/2)(16/25)^\ell<\epsilon/4$. Enumerate all length-$\ell$ rung sequences ending in $0$. Using~\eqref{eq:ladder}, estimate each final coupling to within $\epsilon/4$ and select the sequence whose estimate is closest to $J$. Identify the final endpoints with those of the original edge.

\begin{lemma}[Simulation by signed unit couplings]\label{lem:unit}
Given a bounded-degree zero-field pairwise Ising model of bounded local strength with explicitly encoded dyadic couplings, one can construct a simple bounded-degree zero-field model with signed unit couplings in deterministic polynomial time. Write $x$ for the original spins and $y$ for the auxiliary spins introduced by the ladders. At $\beta=1$, the projection
\[
 \pi(x,y)=x
\]
has log-weight error at most $0.01$.
\end{lemma}
Appendix~\ref{app:ladders} derives~\eqref{eq:ladder} and proves Lemma~\ref{lem:unit}. Its approximation argument also applies to the antiferromagnetic ladders in Section~\ref{sec:proof-regular}.

\begin{proof}[Proof of Theorem~\ref{thm:unit}]
\proofstep{Combining the error bounds.}
We track the error of the instances constructed from the amplified circuit. This gives the slack needed for approximation, which an arbitrary instance at the promise boundary might lack.

\begin{table}[!ht]
\centering
\small
\setlength{\tabcolsep}{4pt}
\begin{tabular}{@{}lll@{}}
\toprule
Stage & Output model & Guarantee\\\midrule
Single-site readout (Lemma~\ref{lem:local-readout}) & Bounded-arity interactions & Error probability $\le0.002$\\
Pairwise implementation (Lemma~\ref{lem:pair}) & Pairwise Ising with fields & Log-weight error $\le0.01$\\
Field removal (Lemma~\ref{lem:remove-fields}) & Zero-field Ising & Log-weight error $\le0.01$\\
Signed unit couplings (Lemma~\ref{lem:unit}) & Zero-field Ising, $J_e=\pm1$ & Log-weight error $\le0.01$\\\bottomrule
\end{tabular}
\caption{Intermediate models and error bounds before amplification of the two-spin bias.}
\label{tab:reduction-summary}
\end{table}
By Lemma~\ref{lem:composition}, the probability of an incorrect two-spin readout is at most
\[
 0.002e^{2(0.01+0.01+0.01)}<0.003.
\]
This proves hardness for $0<\delta\le0.49$.

\proofstep{Amplifying the two-spin bias.}
For $0.49<\delta<1/2$, we amplify the agreement bias of the physical spins $u,v$ by sharing them across copies of the graph. The earlier amplification in Lemma~\ref{lem:conditional-amplification} acted on the circuit before encoding.

Write $R=p_{uv}/(1-p_{uv})$ for the agreement odds. Remove the edge $uv$ if present to avoid parallel edges when we combine copies. Its removal multiplies the odds by $e^{-2J_{uv}}$. Thus the updated odds $R'$ satisfy $R'\ge q=99/e^2>1$ on YES inputs and $R'\le1/q$ on NO inputs.

Take $k$ copies sharing only $u,v$. If $T_{ab}$ is the weight of one copy after edge removal at fixed endpoint signs, spin reversal gives $T_{++}=T_{--}$ and $T_{+-}=T_{-+}$. The new odds are $2T_{++}^k/(2T_{+-}^k)=(R')^k$. Choose $k$ with $q^k\ge(1/2+\delta)/(1/2-\delta)$. Since $k$ depends only on $\delta$, the maximum degree remains bounded by a constant $D_\delta$.

\proofstep{Membership.}
Membership follows from Lemma~\ref{lem:membership}.
\end{proof}

%==========================================================================
% Uniform Antiferromagnetic Interactions
%==========================================================================
\section{Uniform Antiferromagnetic Interactions}\label{sec:proof-regular}
We prove Theorem~\ref{thm:regular} by converting the signed unit-coupling construction at $\beta=1$ into a simple regular graph with every coupling equal to $-1$. Section~\ref{sec:af-simulation} replaces the signed edges by antiferromagnetic constructions while keeping the agreement error small. Section~\ref{sec:regularization} makes the graph regular while preserving the joint law of the original spins, so the two marked sites retain the required agreement gap.
\ifTemperatureBoundary
Section~\ref{sec:retune} then adapts the bounded-degree construction to the effective coupling used in the cubic-graph proof.
\fi

\subsection{Simulating signed interactions}\label{sec:af-simulation}
We use the signed unit graph constructed in Section~\ref{sec:proof-unit} before amplification. In that construction, we could choose rung strengths directly from $\{-1,0,+1\}$. With only antiferromagnetic interactions available, we must first construct a suitable set of effective rung strengths.

Recall from~\eqref{eq:ladder} that extending both rails of a ladder and adding a rung of effective strength $b$ changes the endpoint coupling from $z$ to
\[
 b+T(z),\qquad T(z)=\atanh(\tanh^2(1)\tanh z).
\]
Making both rails antiferromagnetic leaves this update unchanged because the rail couplings enter through the product $\tanh(-1)\tanh(-1)=\tanh^2(1)$. Since $T$ contracts on $I=[-3/2,3/2]$, it remains to realize enough rung strengths $b$ using only negative unit edges so that the intervals $b+T(I)$ cover $I$.

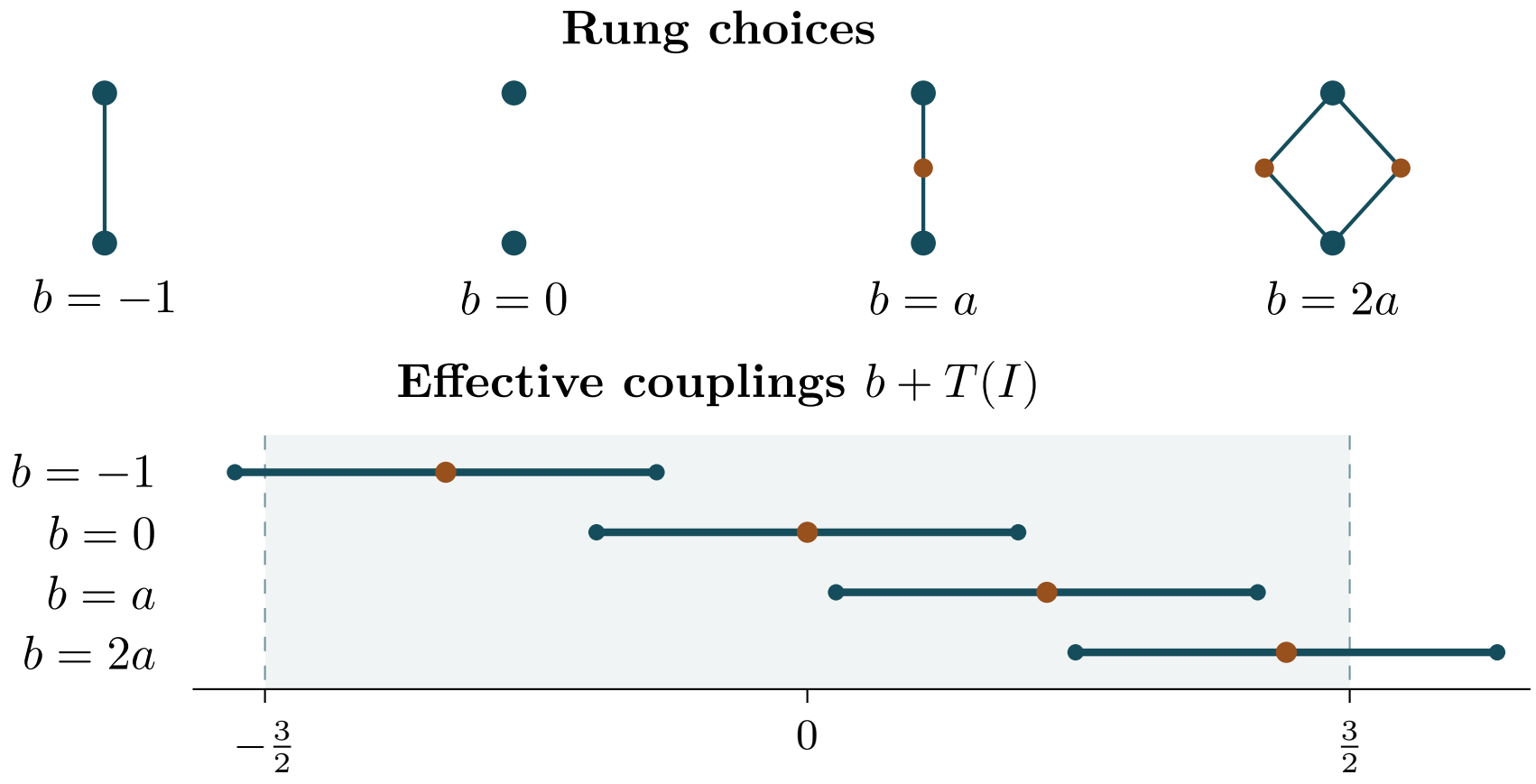
\begin{figure}[htbp]
\centering
\begin{tikzpicture}[font=\small,edge/.style={draw=ink,thick}]
\node[font=\small\bfseries] at (6,1.55) {Rung choices};
\foreach \u/\k/\b in {1.5/0/-1,4.5/1/0,7.5/2/a,10.5/3/2a}{
  \begin{scope}[shift={(\u,0)}]
  \ifnum\k=0 \draw[edge] (0,0)--(0,1.1);\fi
  \ifnum\k=2 \draw[edge] (0,0)--(0,1.1); \fill[warm] (0,.55) circle (2pt);\fi
  \ifnum\k=3
    \foreach \v in {-.5,.5}{
      \draw[edge] (0,0)--(\v,.55)--(0,1.1);
      \fill[warm] (\v,.55) circle (2pt);}
  \fi
  \foreach \v in {0,1.1}{\fill[ink] (0,\v) circle (2.6pt);}
  \node at (0,-.4) {$b=\b$};
  \end{scope}}
\node[font=\small\bfseries] at (6,-1.04) {Effective couplings $b+T(I)$};
% Coordinates in coupling units, rescaled horizontally.
\pgfmathsetmacro{\aval}{ln((exp(2)+exp(-2))/2)/2}
\pgfmathsetmacro{\tval}{(exp(2)-1)/(exp(2)+1)}
\pgfmathsetmacro{\argval}{\tval*\tval*(exp(3)-1)/(exp(3)+1)}
\pgfmathsetmacro{\radval}{ln((1+\argval)/(1-\argval))/2}
\begin{scope}[shift={(6.65,0)},x=2.65cm]
\fill[ink!6] (-1.5,-1.41) rectangle (1.5,-3.27);
\foreach \u in {-1.5,1.5}{\draw[ink!60,dashed] (\u,-1.41)--(\u,-3.27);}
\foreach \u/\v/\b in {-1/-1.68/-1,0/-2.12/0,\aval/-2.56/a,2*\aval/-3/2a}{
  \node[anchor=east] at (-1.75,\v) {$b=\b$};
  \draw[ink,line width=1.6pt] ({\u-\radval},\v)--({\u+\radval},\v);
  \foreach \d in {-1,1}{\fill[ink] ({\u+\d*\radval},\v) circle[radius=1.7pt];}
  \fill[warm] ({\u},\v) circle[radius=2.2pt];}
\draw[thin] (-1.7,-3.27)--(2,-3.27);
\foreach \u/\b in {-1.5/-\tfrac{3}{2},0/0,1.5/\tfrac{3}{2}}{
  \draw (\u,-3.27)--(\u,-3.37) node[below,font=\footnotesize] {$\b$};}
\end{scope}
\end{tikzpicture}
\caption{The dark dots mark the rail vertices. All edges have coupling $-1$. Orange vertices are internal to the paths. Below, each interval is centered at its rung coupling $b$ (orange dot) and has half-width $T(3/2)$. Together they cover the shaded interval $I=[-3/2,3/2]$.}
\label{fig:rung-cover}
\end{figure}

Use a negative edge, no edge, or one or two internally disjoint negative paths of length two for the transverse interaction. The left panel of Figure~\ref{fig:overview-antiferro} illustrates the two-edge path. For endpoint spins $x,y$, summing over the middle spin $z$ of a two-edge path gives
\[
 \sum_{z=\pm1}e^{-xz-zy}=2\cosh(x+y)
 =\begin{cases}2\cosh 2 & x=y,\\2 & x\ne y.\end{cases}
\]
The path thus favors agreement. Parallel paths multiply these weights, so the available effective rung couplings are
\[
 -1,\quad 0,\quad a,\quad 2a,\qquad a=\tfrac12\log\cosh 2.
\]
Figure~\ref{fig:rung-cover} shows how these four choices cover the target interval.

Since $1/2<a<1$, every point in $I$ lies within $1/2$ of one of these couplings. Thus the four translates of $T(I)$ cover $I$, and Lemma~\ref{lem:ladder-cover} in Appendix~\ref{app:ladders} applies to every target in $[-1/2,1/2]\subset T(I)$. For $M$ original edges, replace each by two ladders targeting $J_e/2$ with error at most $1/[200(M+1)]$ each. The outermost rung is absent. Old degrees at most double, and internal degrees are at most four. The total log-weight error is at most $2M/[200(M+1)]<0.01$.

\subsection{Making the graph regular}\label{sec:regularization}
\begin{proof}[Proof of Theorem~\ref{thm:regular}]
Apply the preceding antiferromagnetic simulation to the signed unit graph constructed in the proof of Theorem~\ref{thm:unit} before the two-spin amplification. The additional log-weight error is at most $0.01$, so Lemma~\ref{lem:composition} bounds the readout error by
\[
 0.002e^{2(0.01+0.01+0.01+0.01)}<0.003.
\]
We now make the graph regular while preserving the joint law of the original spins.

\proofstep{Construction.} The right panel of Figure~\ref{fig:overview-antiferro} illustrates how a bridge fills one missing degree. Choose a fixed odd $d\ge5$ at least the degree bound. In $K_{d+2}$ delete the two edges of a three-vertex path and a perfect matching on the remaining $d-1$ vertices. Each vertex starts with degree $d+1$. The middle vertex loses two edges and every other vertex loses one, leaving a single port of degree $d-1$. For each missing unit of degree attach a fresh copy by a bridge to that middle vertex. All edges are antiferromagnetic.

\proofstep{Analysis.} For an old endpoint spin $x$, write $z_j$ for the port spin and $H_G$ for the internal energy of the attached copy. By the substitution $z\mapsto-z$,
\[
 F(x)=\sum_z e^{-H_G(z)-xz_j}=\sum_z e^{-H_G(z)+xz_j}=F(-x).
\]
Each attachment therefore multiplies every original weight by the same constant. This preserves the joint law of the original spins and gives a simple $d$-regular graph. Apply Lemma~\ref{lem:membership} for membership.
\end{proof}
\ifTemperatureBoundary
\subsection{Simulating antiferromagnets at arbitrary fixed temperatures}\label{sec:retune}
The cubic-graph construction in Section~\ref{sec:cubic} induces an effective coupling whose strength $K$ depends on the physical temperature. We therefore simulate the unit-coupling antiferromagnet at inverse temperature $1$ by another unit-coupling antiferromagnet at any fixed inverse temperature $K>0$. At this intermediate stage, a degree bound depending on $K$ suffices because the construction in Section~\ref{sec:cubic} will enforce degree three.

\begin{lemma}[Simulation at a fixed positive inverse temperature]\label{lem:retune}
For every fixed polynomial-time computable $K>0$, a deterministic reduction gives a bounded-degree simple antiferromagnet with unit interactions and zero field at inverse temperature $K$, with agreement at least $0.99$ on YES inputs and at most $0.01$ on NO inputs.
\end{lemma}
\begin{proof}
Take the output of the proof of Theorem~\ref{thm:regular}, whose error is below $0.003$. Absorbing the inverse temperature into the couplings, our task is to approximate each original coupling $-1$ using edges of strength $-K$. Put $u=\tanh K$ and $c=\atanh(u^3)$. A negative path of length three gives endpoint factor proportional to $1-u^3xy$: expanding the edge factors leaves only the empty set and the full path after summing the two internal spins.

Use $j$ such paths in parallel as a rung, with private interiors. Two negative rails update the effective coupling by
\[
 z\mapsto-jc+T(z),\qquad T(z)=\atanh(u^2\tanh z).
\]
Here $T(K)=c$ and $0<T'\le u^2<1$. Choose fixed integers $h,q$ with $B=hc>K$ and $1/q<c$. The intervals $[-jc-T(B),-jc]$ for $0\le j\le h$ cover $[-B,0]$ because $T(B)>c$. Even with the outer rung absent, $-1/q$ lies in the image.

For $M$ old edges take $\epsilon=0.01/[q(M+1)]$. Applying Lemma~\ref{lem:ladder-cover} of Appendix~\ref{app:ladders} on $[-B,0]$ with contraction factor $u^2$ gives a ladder of length $O_K(\log(1/\epsilon))$ approximating $-1/q$ within $\epsilon$. Use $q$ such ladders in parallel per edge. Strict inequalities allow the constants to be found by interval arithmetic. The total log error is at most $0.01$, so the error probability is below $0.003e^{0.02}<0.01$. Degree depends only on $K$ and the outer rung is absent.
\end{proof}
%==========================================================================
% A Computational Transition on Cubic Graphs
%==========================================================================
\section{A Computational Transition on Cubic Graphs}\label{sec:cubic}
We first prove the hardness part of Theorem~\ref{thm:transition} for $\beta>\beta_c$. Section~\ref{sec:phase-gadgets} uses the two phases of an auxiliary graph to represent a logical spin. Section~\ref{sec:cubic-readout} uses these graphs to implement the interactions of Section~\ref{sec:retune} and recover the logical correlation from two terminal spins. Section~\ref{sec:cubic-completion} controls the approximation error and completes the graph to degree three. Finally, Section~\ref{sec:critical-algorithm} gives a deterministic algorithm up to and including the tree uniqueness threshold.

\subsection{Phase gadgets in the nonuniqueness regime}\label{sec:phase-gadgets}
Fix $\beta>\beta_c$ and write $t=\tanh\beta$. We encode a logical spin in the \emph{phase} of a spin configuration on a bipartite graph of maximum degree three. Antiferromagnetic interactions favor two opposite patterns of order. In one, spins on the designated side tend to be positive and those on the other side tend to be negative. In the other, these preferences are reversed (Figure~\ref{fig:phase-patterns}).

The phase label $Y\in\{-1,+1\}$ records which pattern prevails. Following Galanis, \v{S}tefankovi\v{c} and Vigoda~\cite[Section~6]{gsvphase}, we compare the numbers of negative spins on the two sides of the core, with ties assigned to a fixed phase. We label the phase with fewer negative spins on the designated side by $+1$.

To read the logical spin from a single terminal, we need the phase to bias the terminal by an amount that persists as the graph grows.

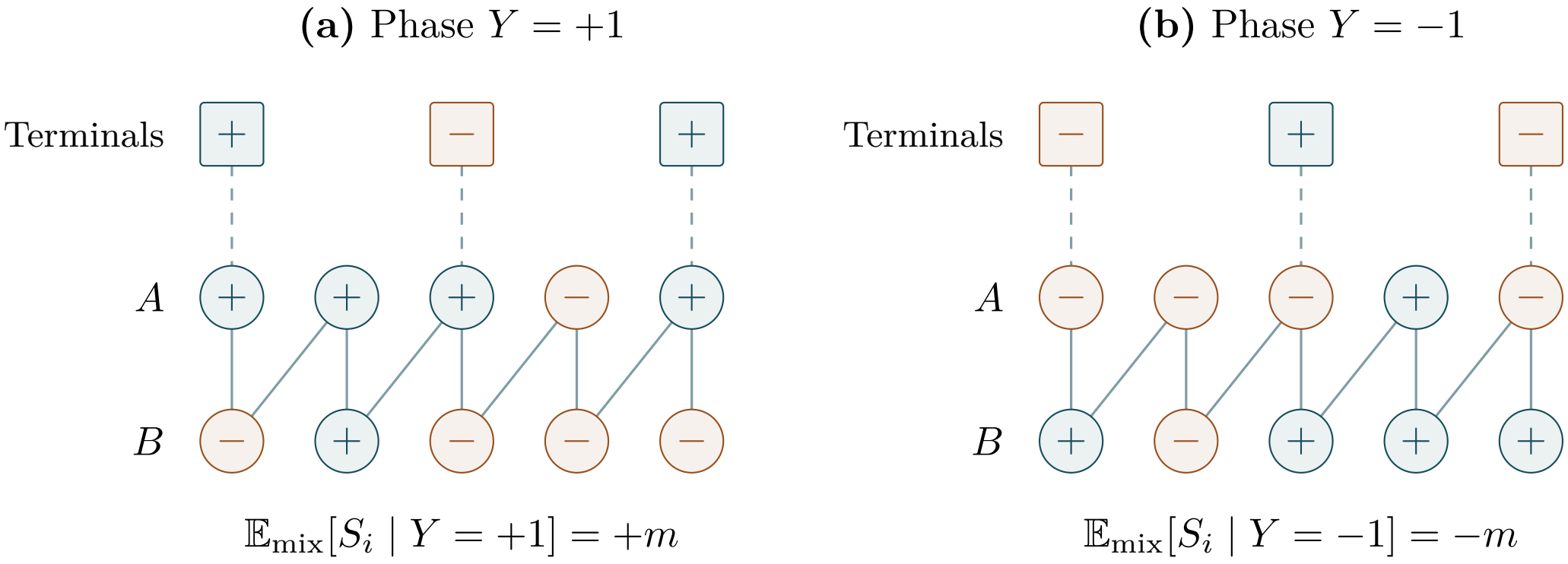
\begin{figure}[htbp]
\centering
\begin{tikzpicture}[font=\small,
 bit/.style={circle,draw=#1,fill=#1!8,text=#1,minimum size=5.5mm,inner sep=0pt},
 link/.style={draw=ink!55,semithick}]
\foreach \offset/\panel/\sign/\other/\poscol/\negcol in
 {0/a/+/-/ink/warm,7.3/b/-/+/warm/ink}{
 \begin{scope}[xshift=\offset cm]
 \node at (2,2.35) {\textbf{(\panel)} Phase $Y=\sign 1$};
 \node[anchor=east,font=\footnotesize] at (-.45,1.42) {Terminals};
 \node[anchor=east] at (-.45,0) {$A$};
 \node[anchor=east] at (-.45,-1.25) {$B$};
 \foreach \i in {0,...,4}{
   \draw[link] (\i,0)--(\i,-1.25);
   \ifnum\i<4 \draw[link] (\i,-1.25)--(\i+1,0);\fi
 }
 \foreach \i in {0,2,4}{
   \draw[link,dashed] (\i,0)--(\i,1.42);
   \ifnum\i=2
     \node[bit=\negcol,rectangle,rounded corners=1pt] at (\i,1.42) {$\other$};
   \else
     \node[bit=\poscol,rectangle,rounded corners=1pt] at (\i,1.42) {$\sign$};
   \fi
 }
 \foreach \i in {0,...,4}{
   \ifnum\i=3
     \node[bit=\negcol] at (\i,0) {$\other$};
   \else
     \node[bit=\poscol] at (\i,0) {$\sign$};
   \fi
   \ifnum\i=1
     \node[bit=\poscol] at (\i,-1.25) {$\sign$};
   \else
     \node[bit=\negcol] at (\i,-1.25) {$\other$};
   \fi
 }
 \node at (2,-2.08) {$\mathbb E_{\mathrm{mix}}[S_i\mid Y=\sign 1]=\sign m$};
 \end{scope}
}
\end{tikzpicture}
\caption{Two illustrative configurations of the same phase gadget. Circles show spins on the two sides $A,B$ of the core, with $A$ the designated side. Squares show terminals on that side. Dashed lines stand for even-length paths through omitted trees. The means below the panels describe the ideal mixture, in which an individual terminal can disagree with the phase.}
\label{fig:phase-patterns}
\end{figure}

Our phase gadgets play the same role as the cylinders in Section~\ref{sec:bounded}, now with maximum degree three. Each gadget is a bipartite graph with two nearly equally likely phases $Y=\pm1$. In the finite zero-field gadget, spin reversal forces $\E[S_i]=0$ at every terminal. Conditioning on the phase reveals the signal. On the designated side, the terminals behave approximately as independent noisy copies of $Y$, with $\E[S_i\mid Y=y]\approx my$. The bias is determined by the positive cavity magnetization of the infinite cubic tree,
\[
 m=\frac{\sqrt{2t-1}}{t}.
\]
A positive solution to the cavity recursion exists precisely in the nonuniqueness regime, where $2t>1$.

We use the random phase gadget of Galanis, \v{S}tefankovi\v{c} and Vigoda~\cite[Section~6]{gsvphase}, also used by Cai et al.~\cite[Section~7.2]{cai}. In zero field we can obtain phase balance directly, without a separate balancing construction.

The randomized construction of the phase gadget is the only source of randomness in our hardness reduction to cubic graphs.

\begin{lemma}[Phase balance and conditional terminal distributions]\label{lem:phase-gadget}
Fix $\beta>\beta_c$ and let $m$ be the positive cavity magnetization above. Given $r\ge1$ and $0<\epsilon<1$, a randomized algorithm running in time polynomial in $r$ and $1/\epsilon$ either reports failure or returns a simple bipartite graph of maximum degree three with $r$ designated terminals of degree at most two on one side. With probability at least $3/4$ it returns a graph for which, simultaneously for both phases $y$ and every terminal configuration $\sigma$ on the chosen terminals,
\begin{equation}\label{eq:terminals}
 \Pr(Y=y)=\frac{1\pm\epsilon}{2},\qquad
 \Pr(S=\sigma\mid Y=y)=(1\pm\epsilon)
 \prod_i\frac{1+my\sigma_i}{2}.
\end{equation}
\end{lemma}
Appendix~\ref{app:phase-gadget} proves Lemma~\ref{lem:phase-gadget}. Here we derive the value of $m$ that determines the terminal bias in~\eqref{eq:terminals}.

\paragraph{Cavity magnetization.}
To compute the terminal bias, we flip all spins on one side of the infinite cubic tree. Since every edge joins opposite sides, this transformation turns every antiferromagnetic interaction into a ferromagnetic one and maps staggered order to uniform magnetization. We can therefore use a single cavity magnetization for both sides. This change of variables is used only in the analysis. All physical interactions in the cubic-graph construction remain antiferromagnetic.

Remove the edge from a vertex to its parent. In the positive phase, the expected spin at the root of the remaining subtree is the \emph{cavity magnetization} $m$. In message-passing terms, $m$ encodes the subtree's contribution to its parent. To compute it, consider a root with spin $s$ and two child subtrees. By symmetry, each child subtree sends the same message $m$.

Before attaching a child to the root, its spin $\sigma$ has probability $(1+m\sigma)/2$. Restoring the edge and summing over $\sigma$ gives the child's contribution, up to a factor independent of $s$,
\[
 \sum_{\sigma=\pm1} e^{\beta s\sigma}\frac{1+m\sigma}{2}
 =\cosh\beta\,(1+tms).
\]
For fixed $s$, the two contributions multiply, so the root has weight $W(s)\propto(1+tms)^2$. Its expectation must again equal $m$, giving the fixed-point equation
\[
 m=\frac{W(+1)-W(-1)}{W(+1)+W(-1)}
 =\frac{2tm}{1+t^2m^2}
 =\tanh(2\atanh(tm)).
\]
For $m>0$, dividing by $m$ gives $t^2m^2=2t-1$, yielding the stated value of $m$.

\subsection{Effective interactions and two-spin readout}\label{sec:cubic-readout}
We replace each logical vertex by a phase gadget and each logical edge by a single physical edge between terminals (Figure~\ref{fig:phase-wiring}). To choose the logical instance, we first determine the interaction that one such edge induces between the phases.

As in Lemma~\ref{lem:terminal-accuracy}, we first compute the intended weights under a phase-mixture distribution and then control the effect of replacing it by the actual law. Here the mixture distribution in~\eqref{eq:terminals} has uniform phases and conditionally independent terminals with mean $my$ in phase $y$. To implement one edge, join terminals $s,s'$ on the designated sides of two distinct gadgets by an antiferromagnetic edge. To compute its effective weight given their phase labels $y,z$, use $e^{-\beta ss'}=\cosh\beta(1-tss')$ and conditional independence to obtain
\[
 \E[e^{-\beta ss'}\mid y,z]=\cosh\beta(1-tm^2yz)
 =C e^{-Kyz},\qquad K=\atanh(tm^2)>0.
\]
In the cylinder construction of Section~\ref{sec:bounded}, we compensated for terminal noise by designing the local test weights explicitly. Here a single physical edge already induces an antiferromagnetic Ising interaction between the phases. Terminal noise changes only the effective coupling strength from $\beta$ to $K$. Section~\ref{sec:retune} lets us choose the logical instance at precisely this inverse temperature.

Apply Lemma~\ref{lem:retune} at this computable $K$. Let $H$ be its graph with $N$ vertices, maximum degree $D$, and marked vertices $u,v$. Apply Lemma~\ref{lem:phase-gadget} once with $r=D+1$ and the precision chosen in Section~\ref{sec:cubic-completion}. If the algorithm reports failure, the reduction returns a fixed $K_4$ with two marked vertices. Otherwise, make $N$ copies of the same graph. Since all copies use the same sampled graph, a single successful draw guarantees the terminal estimates for all $N$ copies.

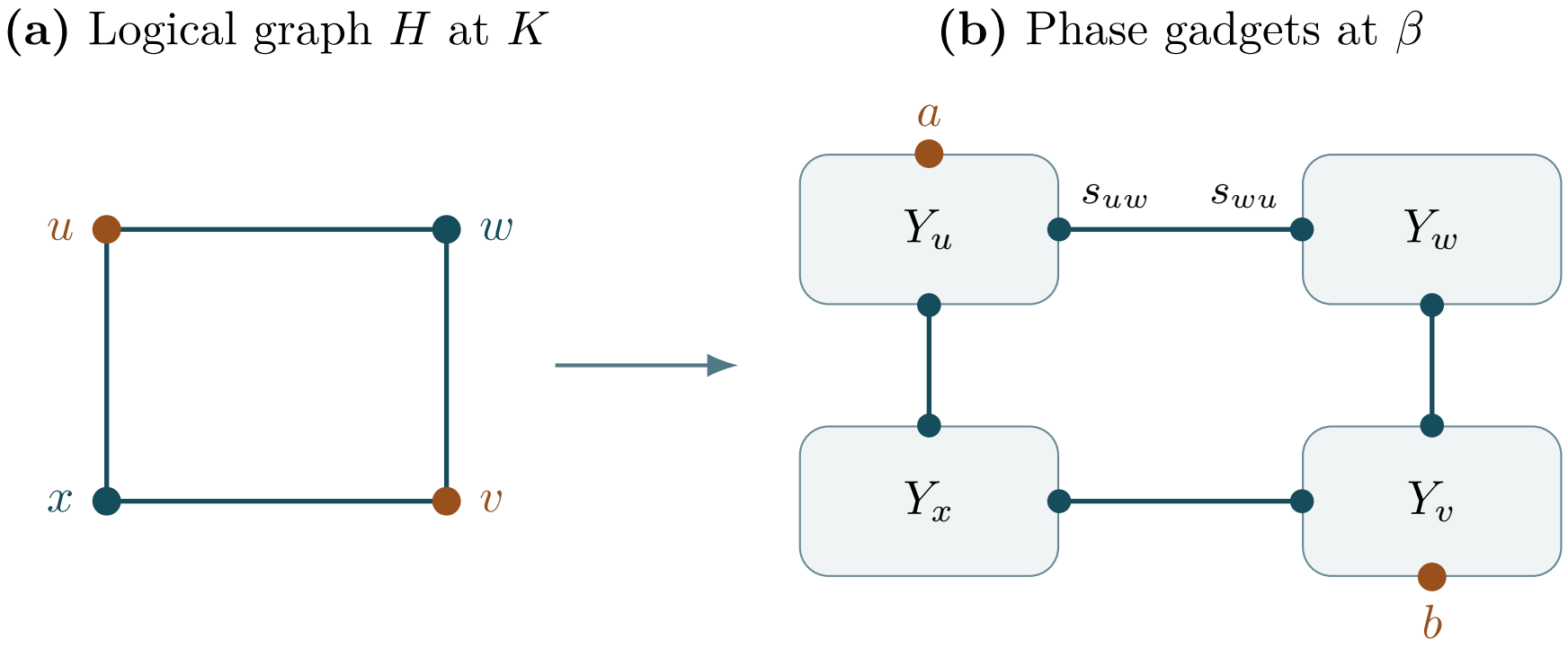
\begin{figure}[htbp]
\centering
\begin{tikzpicture}[font=\small,wire/.style={ink,line width=1pt},
 gadget/.style={draw=ink!65,fill=ink!6,rounded corners=6pt,
 minimum width=19mm,minimum height=11mm,inner sep=0pt}]
\node at (0,2.45) {\textbf{(a)} Logical graph $H$ at $K$};
\node at (6.65,2.45) {\textbf{(b)} Phase gadgets at $\beta$};
\draw[wire] (-1.25,1) rectangle (1.25,-1);
\foreach \i/\x/\y/\side/\col in {u/-1.25/1/left/warm,w/1.25/1/right/ink,
 x/-1.25/-1/left/ink,v/1.25/-1/right/warm}{
 \fill[\col] (\x,\y) circle (3pt) node[\side=3pt] {$\i$};}
\draw[-{Latex},ink!75,thick] (2.05,0)--(3.4,0);
\foreach \i/\x/\y in {u/4.8/1,w/8.5/1,x/4.8/-1,v/8.5/-1}{
 \node[gadget] (g\i) at (\x,\y) {$Y_{\i}$};}
\foreach \i/\j in {u.east/w.west,x.east/v.west,u.south/x.north,w.south/v.north}{
 \draw[wire] (g\i)--(g\j);
 \fill[ink] (g\i) circle (2.5pt) (g\j) circle (2.5pt);}
\node[above right=1pt,font=\footnotesize] at (gu.east) {$s_{uw}$};
\node[above left=1pt,font=\footnotesize] at (gw.west) {$s_{wu}$};
\fill[warm] (gu.north) circle (3pt) node[above=2pt] {$a$};
\fill[warm] (gv.south) circle (3pt) node[below=2pt] {$b$};
\end{tikzpicture}
\caption{From logical edges to physical interactions. Each shaded region represents one gadget with phase $Y_i$. Each logical edge uses a fresh pair of dark terminals joined by a single antiferromagnetic edge. The orange terminals $a,b$ represent the marked vertices $u,v$ and are reserved for readout. Gadget interiors and the final degree completion are omitted.}
\label{fig:phase-wiring}
\end{figure}

For each edge $ij\in E(H)$, let $s_{ij}$ and $s_{ji}$ be the terminal spins used at $i$ and $j$, respectively. Write $\mu_{\mathrm{wired}}$ for the law obtained by reweighting the ideal mixture by the new edge factors. Before wiring, the phases are uniform and independent. Given the phases, the edge factors involve disjoint sets of independent terminals, so their expectations factor.
\[
\begin{aligned}
 \mu_{\mathrm{wired}}(Y=y)
 &\propto 2^{-N}\mathbb E_{\mathrm{mix}}\!\left[
 \prod_{ij\in E(H)}e^{-\beta s_{ij}s_{ji}}\,\middle|\,Y=y\right]\\
 &=2^{-N}\prod_{ij\in E(H)} C e^{-K y_i y_j}\\
 &\propto \exp\!\left(-K\sum_{ij\in E(H)}y_i y_j\right).
\end{aligned}
\]
Thus the phase marginal of $\mu_{\mathrm{wired}}$ is exactly the Gibbs law on $H$ at inverse temperature $K$.

Reserve terminal $a$ for readout at $u$ and terminal $b$ at $v$. Neither terminal enters a wiring factor. Conditional on the phases, their distribution in the mixture therefore remains a product, giving
\[
 \E_{\mathrm{wired}}[s_as_b\mid Y]= (mY_u)(mY_v).
\]
Averaging over the phases yields
\[
 \boxed{\langle s_as_b\rangle_{\mathrm{wired}}=m^2\langle Y_uY_v\rangle_{H,K}.}
\]
In this mixture model the readout preserves the sign of the logical correlation and reduces its magnitude by a factor of $m^2$. For every fixed $\beta>\beta_c$, this factor is a positive constant independent of the instance size.

\subsection{Completing the hardness reduction}\label{sec:cubic-completion}
It remains to control the error from replacing the mixture distribution by the actual terminal law and to complete the graph to degree three. The agreement bias under the mixture distribution is at least $0.49m^2$ in the correct direction. Choose a dyadic $\epsilon$ of order $m^2/N$ with $\epsilon\le m^2/(1000N)$. With probability at least $3/4$ over the single draw in Lemma~\ref{lem:phase-gadget}, every copy satisfies~\eqref{eq:terminals}. Before wiring, the joint phase and terminal weights have relative factors between $(1-\epsilon)^{2N}$ and $(1+\epsilon)^{2N}$. Multiplying by the same nonnegative wiring factors and summing preserves these bounds. We assume no independence in the actual wired system. Normalization changes the agreement probability by at most $e^{8N\epsilon}-1<0.009m^2$. The remaining agreement bias is at least
\[
  (0.49-0.009)m^2=0.481m^2>\tfrac25m^2=\delta(\beta).
\]

Each terminal receives at most one new edge. For every missing degree, subdivide one edge of a fresh $K_4$ and attach its new vertex by a bridge. Use negative unit edges throughout. Spin reversal beyond the bridge preserves the original marginal exactly. This yields a simple cubic graph in polynomial time. Lemma~\ref{lem:membership} gives membership, establishing \post-completeness for the gap $\delta(\beta)$ whenever $\beta>\beta_c$.

\subsection{The uniqueness regime and criticality}\label{sec:critical-algorithm}
Above the threshold, a nonzero cavity magnetization allowed us to encode postselected computation in a two-spin correlation. We now show that for $\beta\le\beta_c$, the influence of unknown boundary spins decays sufficiently fast to give a deterministic polynomial-time algorithm for every fixed promise gap.

\paragraph{Truncating the self-avoiding walk tree.}
By spin reversal, $p_{uv}=\Pr(s_v=+1\mid s_u=+1)$. We use Weitz's self-avoiding walk tree~\cite{weitz} in its two-spin formulation~\cite{sst}. This tree represents the desired marginal exactly but can have exponentially many vertices. We therefore ask how many levels suffice to determine which side of $1/2$ the marginal lies on.

Root the tree at $v$, fix every copy of $u$ to $+1$, and fix the leaves that close cycles according to the usual neighbor ordering. Truncate the tree at a chosen depth. Only the newly exposed, unpinned leaves have unknown spins. This argument applies to maximum degree three.

Write $t=\tanh\beta$. For a spin $s$ with $p=\Pr(s=+1)$ and magnetization $m=2p-1$, define its \emph{effective field} $h$ by
\[
 h:=\frac12\log\frac{p}{1-p}=\atanh m,
 \qquad
 \Pr(s=\sigma)=\frac{e^{h\sigma}}{2\cosh h}
 \quad(\sigma=\pm1).
\]
The cases $p=0,1$ are understood by taking limits. On the tree, $h$ summarizes the influence of a subtree on its root and can be nonzero even in the absence of external fields.

Suppose a child has effective field $h$ when disconnected from its parent. Restoring the antiferromagnetic edge and summing over the child spin $\sigma$ gives, for parent spin $s$,
\[
 \sum_{\sigma=\pm1} e^{-\beta s\sigma}\frac{e^{h\sigma}}{2\cosh h}
 =\frac{\cosh(h-\beta s)}{\cosh h}
 =\cosh\beta\,(1-st\tanh h)
 \propto e^{-sf(h)},
\]
where $f(h)=\atanh(t\tanh h)$ and the proportionality factor is independent of $s$. The subtree weights multiply, so each child contributes $-f(h)$ to the parent's effective field.

Since $f'$ is even and nonincreasing on the positive half-line, an interval of half-width $B$ maps to one of half-width at most $f(B)$. Here $B$ measures uncertainty in the field due to the truncation. Pinned leaves have zero uncertainty. With at most two children away from the root, half-widths are bounded by
\[
 B_0=\infty,\qquad B_{k+1}=2f(B_k).
\]
The root has at most three children. Evaluating $(1+\tanh h)/2$ at the midpoint of its field interval incurs error at most $3f(B_k)/2$.

\paragraph{Below the threshold ($\beta<\beta_c$).}
Since $f(0)=0$ and $f'(h)\le t$, we have $B_{k+1}\le 2tB_k$ for $k\ge1$. Here $2t<1$, so the uncertainty decays exponentially from $B_1=2\beta$,
\[
 B_k\le 2\beta(2t)^{k-1}\qquad(k\ge1).
\]

\paragraph{At criticality ($\beta=\beta_c$).}
Now $2t=1$, so the linear bound gives only $B_{k+1}\le B_k$. To see why the uncertainty still vanishes, set $x_k=\tanh B_k$. Then $x_0=1$, and the update is the same nonlinear map whose positive fixed point gives the cavity magnetization in Section~\ref{sec:phase-gadgets}, now evaluated at $t=1/2$,
\[
 x_{k+1}=\tanh\!\left(2\atanh(x_k/2)\right)
 =\frac{x_k}{1+x_k^2/4}.
\]
Taking inverse squares gives a uniform lower bound on the increase at each step,
\[
 \frac{1}{x_{k+1}^2}
 =\frac{1}{x_k^2}+\frac12+\frac{x_k^2}{16}
 \ge \frac{1}{x_k^2}+\frac12.
\]
Summing from step $0$ to step $k-1$ yields
\[
 \boxed{x_k\le\frac{1}{\sqrt{1+k/2}}.}
\]
Since $f(B_k)=\atanh(x_k/2)\le x_k$ for $0\le x_k\le1$, the error in the root marginal is at most $3x_k/2=O((k+1)^{-1/2})$.

\paragraph{Running time and precision.}
To make the truncation error smaller than $\delta/2$, it suffices to explore the tree to depth
\[
 \begin{cases}
 O_\beta(\log(1/\delta)) & \text{if }\beta<\beta_c,\\
 O(\delta^{-2}) & \text{if }\beta=\beta_c.
 \end{cases}
\]
In both cases the promise gap is fixed and the maximum degree is three, so the size of the truncated tree is bounded independently of the input graph size.

The critical edge weight ratio is $1/3$. More generally one can round edge log weights to a sufficiently small multiple of $\delta$ divided by tree size and use Lemma~\ref{lem:composition} on each extremal boundary condition. This leaves total error below $\delta$. Comparing the resulting estimate with $1/2$ therefore decides the promised instance. This completes the proof of Theorem~\ref{thm:transition}.
\fi

\section*{Acknowledgments}
RH was supported by JST PRESTO (Grant No.~JPMJPR23F9) and JST ASPIRE (Grant No.~JPMJAP26A4), Japan.

\section*{AI usage statement}
The results of this paper emerged from an attempt to establish a stronger hardness result for Gibbs sampling. This investigation led to the \textsf{PostBPP}-hardness results presented here. The technical proofs were developed primarily by GPT-6.2 Astra through discussions with the author. GPT-6.3 Astra (low reasoning effort) was used solely for the preparation of the manuscript. The author takes full responsibility for the results and the contents of this paper.

%==========================================================================
% Bibliography (edit the entries here, not in the generated file)
%==========================================================================

\begingroup
\small
\bibliographystyle{alpha}
\bibliography{postbpp-generated}

\newcommand{\etalchar}[1]{$^{#1}$}
\begin{thebibliography}{WMTB76}

\bibitem[ALO24]{alo}
N.~Anari, K.~Liu, and S.~{Oveis Gharan}.
\newblock {\href{https://doi.org/10.1137/20M1367696}{Spectral Independence in
  High-Dimensional Expanders and Applications to the Hardcore Model}}.
\newblock {\em SIAM J. Comput.}, 53(6):FOCS20--1--FOCS20--37, 2024.

\bibitem[BCL24]{bcl}
T.~Bergamaschi, C.-F. Chen, and Y.~Liu.
\newblock {\href{https://arxiv.org/abs/2404.14639}{Quantum computational
  advantage with constant-temperature Gibbs sampling}}.
\newblock In {\em FOCS}, pages 1063--1085, 2024.

\bibitem[BDOT08]{bdot}
S.~Bravyi, D.~P. DiVincenzo, R.~I. Oliveira, and B.~M. Terhal.
\newblock {\href{https://arxiv.org/abs/quant-ph/0606140}{The complexity of
  stoquastic local Hamiltonian problems}}.
\newblock {\em Quantum Inf. Comput.}, 8(5):361--385, 2008.

\bibitem[CBB10]{cbb}
E.~Crosson, D.~Bacon, and K.~R. Brown.
\newblock {\href{https://arxiv.org/abs/1006.4388}{Making Classical Ground State
  Spin Computing Fault-Tolerant}}.
\newblock {\em Phys. Rev. E}, 82:031106, 2010.

\bibitem[CCYZ25]{criticalising}
X.~Chen, Z.~Chen, Y.~Yin, and X.~Zhang.
\newblock {\href{https://arxiv.org/abs/2411.03413}{Rapid mixing at the
  uniqueness threshold}}.
\newblock In {\em STOC}, pages 879--890, 2025.

\bibitem[CGG{\etalchar{+}}16]{cai}
J.-Y. Cai, A.~Galanis, L.~A. Goldberg, H.~Guo, M.~Jerrum, D.~{\v S}tefankovi{\v
  c}, and E.~Vigoda.
\newblock {\href{https://arxiv.org/abs/1311.4451v4}{\#BIS-hardness for 2-spin
  systems on bipartite bounded degree graphs in the tree non-uniqueness
  region}}.
\newblock {\em J. Comput. Syst. Sci.}, 82(5):690--711, 2016.
\newblock {arXiv:1311.4451v4}.

\bibitem[CHB84]{cowley}
R.~A. Cowley, M.~Hagen, and D.~P. Belanger.
\newblock {\href{https://doi.org/10.1088/0022-3719/17/21/010}{An experimental
  study of the critical fluctuations in a two-dimensional Ising model}}.
\newblock {\em J. Phys. C: Solid State Phys.}, 17(21):3763--3775, 1984.

\bibitem[CJM{\etalchar{+}}26]{edgetilt}
X.~Chen, Z.~Ju, T.~Miao, Y.~Yin, and X.~Zhang.
\newblock {\href{https://arxiv.org/abs/2604.10525}{Edge-tilting field dynamics:
  Rapid mixing at the uniqueness threshold and optimal mixing for
  Swendsen--Wang dynamics}}.
\newblock arXiv:2604.10525, 2026.

\bibitem[CM24]{chenmossel}
Z.~Chen and E.~Mossel.
\newblock {\href{https://doi.org/10.4230/LIPIcs.ITCS.2024.30}{Influence
  Maximization in Ising Models}}.
\newblock In {\em ITCS, LIPIcs 287}, pages 30:1--30:14, 2024.

\bibitem[DC16]{universal}
G.~{De las Cuevas} and T.~S. Cubitt.
\newblock {\href{https://arxiv.org/abs/1406.5955}{Simple universal models
  capture all classical spin physics}}.
\newblock {\em Science}, 351(6278):1180--1183, 2016.

\bibitem[Dob68]{dobrushin}
R.~L. Dobrushin.
\newblock {\href{https://www.mathnet.ru/eng/tvp839}{The description of the
  random field by its conditional distributions and its regularity
  conditions}}.
\newblock {\em Teor. Veroyatnost. i Primenen.}, 13(2):201--229, 1968.

\bibitem[FH16]{fh}
E.~Farhi and A.~W. Harrow.
\newblock {\href{https://arxiv.org/abs/1602.07674}{Quantum supremacy through
  the quantum approximate optimization algorithm}}.
\newblock arXiv:1602.07674, 2016.

\bibitem[GJ19]{gjcorr}
L.~A. Goldberg and M.~Jerrum.
\newblock {\href{https://arxiv.org/abs/1810.05830}{Approximating Pairwise
  Correlations in the Ising Model}}.
\newblock {\em ACM Trans. Comput. Theory}, 11(4):23:1--23:20, 2019.
\newblock {arXiv:1810.05830}.

\bibitem[GJM15]{gjm}
L.~A. Goldberg, M.~Jerrum, and C.~McQuillan.
\newblock {\href{https://arxiv.org/abs/1208.4987}{Approximating the partition
  function of planar two-state spin systems}}.
\newblock {\em J. Comput. Syst. Sci.}, 81(1):330--358, 2015.
\newblock {arXiv:1208.4987}.

\bibitem[Gol06]{goldreich}
O.~Goldreich.
\newblock {\href{https://doi.org/10.1007/11685654_12}{On Promise Problems: A
  Survey}}.
\newblock In {\em Theoretical Computer Science: Essays in Memory of Shimon
  Even, LNCS 3895}, pages 254--290. Springer, 2006.

\bibitem[GP12]{guperales}
M.~Gu and \'A. Perales.
\newblock {\href{https://doi.org/10.1103/PhysRevE.86.011116}{Encoding universal
  computation in the ground states of Ising lattices}}.
\newblock {\em Phys. Rev. E}, 86:011116, 2012.

\bibitem[G{\v S}V16]{gsvphase}
A.~Galanis, D.~{\v S}tefankovi{\v c}, and E.~Vigoda.
\newblock {\href{https://arxiv.org/abs/1203.2226v3}{Inapproximability of the
  partition function for the antiferromagnetic Ising and hard-core models}}.
\newblock {\em Combin. Probab. Comput.}, 25(4):500--559, 2016.
\newblock {arXiv:1203.2226v3}.

\bibitem[G{\v S}V20]{gsv}
A.~Galanis, D.~{\v S}tefankovi{\v c}, and E.~Vigoda.
\newblock {\href{https://arxiv.org/abs/2004.09238}{The complexity of
  approximating averages on bounded-degree graphs}}.
\newblock In {\em FOCS}, pages 1345--1355, 2020.

\bibitem[G{\v S}V22]{obs2022}
A.~Galanis, D.~{\v S}tefankovi{\v c}, and E.~Vigoda.
\newblock {\href{https://doi.org/10.4230/LIPIcs.ICALP.2022.63}{Approximating
  Observables Is as Hard as Counting}}.
\newblock In {\em ICALP, LIPIcs 229}, pages 63:1--63:18, 2022.

\bibitem[HHT97]{hht}
Y.~Han, L.~A. Hemaspaandra, and T.~Thierauf.
\newblock {\href{https://doi.org/10.1137/S0097539792240467}{Threshold
  Computation and Cryptographic Security}}.
\newblock {\em SIAM J. Comput.}, 26(1):59--78, 1997.

\bibitem[KLR22]{klr}
F.~Koehler, H.~Lee, and A.~Risteski.
\newblock {\href{https://proceedings.mlr.press/v178/koehler22a.html}{Sampling
  Approximately Low-Rank Ising Models: MCMC meets Variational Methods}}.
\newblock In {\em COLT, PMLR 178}, pages 4945--4988, 2022.

\bibitem[RW26]{rw}
J.~Rajakumar and J.~D. Watson.
\newblock {\href{https://arxiv.org/abs/2408.01516}{Gibbs Sampling gives Quantum
  Advantage at Constant Temperatures with $O(1)$-Local Hamiltonians}}.
\newblock {\em Quantum}, 10:1981, 2026.

\bibitem[SS14]{sly2012computational}
A.~Sly and N.~Sun.
\newblock {\href{https://arxiv.org/abs/1203.2602}{The computational hardness of
  counting in two-spin models on $d$-regular graphs}}.
\newblock {\em Ann. Probab.}, 42(6):2383--2416, 2014.

\bibitem[SST14]{sst}
A.~Sinclair, P.~Srivastava, and M.~Thurley.
\newblock {\href{https://arxiv.org/abs/1107.2368}{Approximation algorithms for
  two-state anti-ferromagnetic spin systems on bounded degree graphs}}.
\newblock {\em J. Stat. Phys.}, 155(4):666--686, 2014.

\bibitem[SV26]{sv}
A.~Sinclair and T.-D. Vuong.
\newblock {\href{https://doi.org/10.4230/LIPIcs.TQC.2026.1}{A Sharp
  Computational Phase Transition for the Partition Function of the
  Transverse-Field Ising Model}}.
\newblock In {\em TQC, LIPIcs 389}, pages 1:1--1:20, 2026.

\bibitem[Vuo26]{vuong}
T.-D. Vuong.
\newblock {\href{https://arxiv.org/abs/2610.02079}{A computational phase
  diagram for the transverse field Ising model}}.
\newblock arXiv:2610.02079, 2026.

\bibitem[Wei06]{weitz}
D.~Weitz.
\newblock {\href{https://doi.org/10.1145/1132516.1132538}{Counting independent
  sets up to the tree threshold}}.
\newblock In {\em STOC}, pages 140--149, 2006.

\bibitem[WMTB76]{wmtb}
T.~T. Wu, B.~M. McCoy, C.~A. Tracy, and E.~Barouch.
\newblock {\href{https://doi.org/10.1103/PhysRevB.13.316}{Spin-spin correlation
  functions for the two-dimensional Ising model: Exact theory in the scaling
  region}}.
\newblock {\em Phys. Rev. B}, 13:316--374, 1976.

\end{thebibliography}
\endgroup
\appendix
%==========================================================================
% Cylinder construction and precision bounds
%==========================================================================
\section{Cylinder construction and precision bounds}\label{app:cylinder}
\begin{proof}[Proof of Lemma~\ref{lem:terminal-accuracy}]
The edge and vertex factors in $e^{-H_{\mathrm{cyl}}}$ determine the parameters needed for the terminal estimate.
In the two-state model of \cite{gjm}, write $(\beta',\gamma',\lambda')$ for the weights of a $00$ edge, a $11$ edge, and a vertex in state $1$, respectively (mixed edges have weight one). The cylinder Hamiltonian gives
\[
 (\beta',\gamma',\lambda')=(1,e^{-16},e^{16}).
\]
In particular, $\lambda'\ge1$, $\beta'\ge1>\gamma'\ge0$, and $\beta'\gamma'<1$. Moreover,
\[
 \beta'(\lambda')^{-1/4}=e^{-4}<0.238,
 \qquad
 \gamma'(\lambda')^{3/8}=e^{-10}<0.238.
\]
The parameter conditions of \cite[Eq.~(1)]{gjm} are therefore satisfied.

\proofstep{Relative accuracy.}
By \cite[Proposition~5]{gjm}, $|\rho_C(\tau)-\rho_{C,\mathrm{mix}}(\tau)|\le\ell^2c^{-d}$ for some $c>1$ and sufficiently large multiples $d$ of 16.
Put $a=\min(p_0,1-p_1)$. Each terminal configuration on one cylinder has probability at least $a^{2\ell}$ under the mixture distribution. Choose a sufficiently large multiple $d$ of $16$ with
\[
 \ell^2c^{-d}\le\alpha a^{2\ell},
 \qquad d=O(\ell+\log(1/\alpha)).
\]
The absolute error bound of \cite[Proposition~5]{gjm} then gives relative error at most $\alpha$ for one cylinder. Independence gives factors between $(1-\alpha)^n$ and $(1+\alpha)^n$ for the joint law, which lie between $e^{-2n\alpha}$ and $e^{2n\alpha}$. Multiplication by common nonnegative factors and summation preserve these inequalities term by term.

\proofstep{Construction time.}
The grid has $4d\ell(2d\ell+1)$ vertices of degree at most four. Its edge and vertex coefficients are fixed integers. The bound on $d$ therefore gives the claimed construction time for $n$ copies.

\proofstep{Computing the terminal probabilities.}
Lemmas 22--23 of~\cite{gjm} approximate $p_0,p_1$ to error $O(\epsilon)$ using finite cylinders with fixed boundary conditions and width $O(\log(1/\epsilon))$. A transfer matrix indexed by row configurations has $2^{O(\log(1/\epsilon))}$ states. Summing the weights with and without the observed bit fixed to one gives the numerator and denominator of its marginal. All terms are positive, so computing the elementary weights to relative error $O(\epsilon)$ divided by the number of local factors suffices for additive error $O(\epsilon)$ in the ratio. Rescaling the tolerance by a constant gives the required precision in polynomial time.
\end{proof}

\paragraph{Rounding the test energies.}
In Lemma~\ref{lem:noisy}, $\det P=p_1-p_0$ is a positive constant and $h\le3$. Thus the entries of $(P^{-1})^{\otimes h}$ have bounded derivatives in a fixed neighborhood of $(p_0,p_1)$. An error of $\epsilon$ in each probability changes each entry of $B_f$ by $O(\epsilon)$ uniformly over the finitely many tests. Since $B_f\ge3/4$, the same bound holds for $-\log B_f$. For each terminal configuration the $mL$ test occurrences contribute one table entry each. Taking $\epsilon$ to be a sufficiently small constant times $\eta_{\mathrm{round}}/(mL+1)$ leaves at most $\eta_{\mathrm{round}}/2$ total error from calibration. Rounding each energy to a dyadic value within $\eta_{\mathrm{round}}/(2(mL+1))$ accounts for at most the remaining $\eta_{\mathrm{round}}/2$.
%==========================================================================
% Pairwise implementations with auxiliary spins
%==========================================================================
\section{Pairwise implementations with auxiliary spins}\label{app:pairwise}
We first allow fields to implement the local tables of Section~\ref{sec:pairwise}. We then adapt the same calculation to the four-spin terms in Section~\ref{sec:field-removal}, where all fields must vanish.

\subsection{Local tables and cubic interactions}
\begin{proof}[Proof of Lemma~\ref{lem:pair}]
Identify bit one with spin $+1$ and bit zero with $-1$. For a local weight $B$ with rounded energy $H_{\mathrm{loc}}$, expand its log weight $F=\log B=-H_{\mathrm{loc}}$ in spin products.
\[
 F(s)=\sum_{S\subseteq\{1,\ldots,k\}}c_S\prod_{i\in S}s_i,\qquad
 c_S=2^{-k}\sum_{s\in\{\pm1\}^k} F(s)\prod_{i\in S}s_i .
\]
Since $k\le\max(3,K+1)$ is bounded, each coefficient is dyadic and can be computed exactly with a constant number of arithmetic operations. Constant terms are absorbed into normalization.

We first realize a cubic interaction of strength $-T$, $T>0$. For the three visible spins $z_i$ and hidden spin $y$ in Figure~\ref{fig:cubic-star}, use the log weight
\[
 ay(1+\textstyle\sum_i z_i)-b(\textstyle\sum_i z_i+\sum_{i<j}z_iz_j),
 \qquad b=\tfrac18\log\cosh(4a).
\]

\begin{figure}[ht]
\centering
\begin{tikzpicture}[font=\small,spin/.style={circle,draw=ink,fill=white,minimum size=6mm,inner sep=1pt}]
\coordinate (a) at (0,0);
\coordinate (b) at (3.5,0);
\coordinate (c) at (1.75,2.15);
\coordinate (h) at (1.75,.78);
\draw[warm,dashed,thick] (a)--(b)--(c)--cycle;
\foreach \v/\i in {a/1,b/2,c/3}{
 \draw[ink,thick] (h)--(\v);
 \node[spin] at (\v) {$z_\i$};
}
\node[spin,fill=ink!12] at (h) {$y$};
\draw[ink,thick] (4.25,1.65)--(5.05,1.65);
\draw[warm,dashed,thick] (4.25,1.05)--(5.05,1.05);
\node[anchor=west] at (5.15,1.65) {Coupling $a$ to the hidden spin};
\node[anchor=west] at (5.15,1.05) {Coupling $-b$ between visible spins};
\node[anchor=west] at (4.15,.35) {Fields: $a$ on $y$, $-b$ on each $z_i$};
\end{tikzpicture}
\caption{Summing over $y$ produces a factor proportional to $e^{-Tz_1z_2z_3}$.}
\label{fig:cubic-star}
\end{figure}
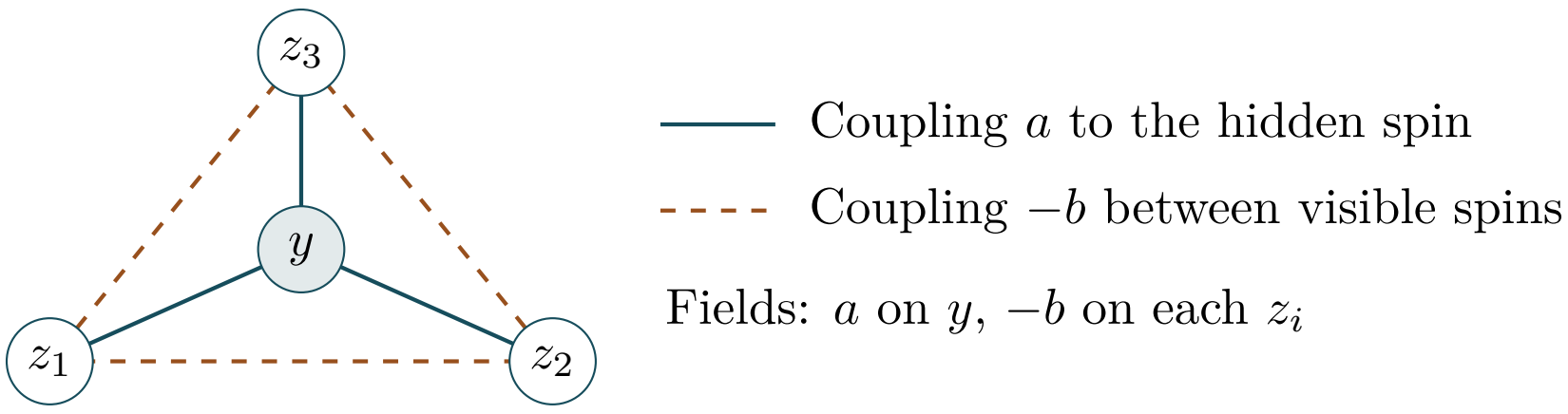
Put $U=1+\sum_i z_i$. Since $U^2=4+2(\sum_i z_i+\sum_{i<j}z_i z_j)$, the sum over $y$ is
\[
 W(U)=\sum_{y=\pm1}e^{ayU-b(U^2-4)/2}
 =2\cosh(aU)e^{-b(U^2-4)/2}.
\]
For an even number of negative spins, $|U|=4$ or $0$, with $\cosh(4a)=e^{8b}$ making the two weights equal. For odd parity, $|U|=2$. The induced cubic coefficient is therefore
\[
 \frac12\log\frac{W(0)}{W(2)}
 =\frac12\log\frac{e^{2b}}{\cosh(2a)}
 =\frac18\log(1-\tanh^4(2a)).
\]
It equals $-T$ for
\begin{equation}\label{eq:star}
 a=\tfrac12\atanh((1-e^{-8T})^{1/4}).
\end{equation}
Negating one $z_i$ reverses the sign.

\proofstep{Higher-order terms.}
For $c\prod_{i=1}^p s_i$ with $p\ge3$ and $c\ne0$, chain $r=p-2$ cubic interactions by sharing one auxiliary spin between consecutive terms. Choose their signs to multiply to $\operatorname{sgn}c$. For fixed external spins the signed triple products run once over all sign strings with product $\lambda=(\operatorname{sgn}c)\prod_i s_i$: the shared spins are determined successively from the left. Summation therefore gives a common factor times $1+\lambda(\tanh T)^r$. Choose $(\tanh T)^r=\tanh|c|$.

\proofstep{Bounds and rounding.}
Each monomial uses private hidden spins. Each table involves a bounded number of spins, its entries are bounded, and each spin occurs in a bounded number of tables. Thus both degree and local strength remain bounded. Round each of the $M$ coefficient occurrences to within $0.01/(M+1)$. The total log error is at most $0.01$. All roots have fixed order, and $|u^{1/r}-v^{1/r}|\le |u-v|^{1/r}$ for nonnegative arguments. Thus logarithmically many working bits suffice even near zero, using interval arithmetic.
\end{proof}

\subsection{Quartic interactions without fields}\label{app:quartic}
In Lemma~\ref{lem:remove-fields}, the substitution $x_i=s_i r_i$ turns each original edge into a four-spin interaction. To implement it without reintroducing external fields, we use the fourth visible spin as a reference for the cubic construction in Figure~\ref{fig:cubic-star}.

\begin{figure}[htbp]
\centering
\begin{tikzpicture}[font=\small,spin/.style={circle,draw=ink,fill=white,minimum size=6mm,inner sep=1pt}]
\foreach \i/\x/\v in {1/0/3,2/4/3,3/4/0,4/0/0}
  \coordinate (p\i) at (\x,\v);
\coordinate (aux) at (2,1.5);
\draw[warm,dashed,thick] (p1)--(p2)--(p3)--(p4)--cycle;
\draw[warm,dashed,thick] (p1) .. controls (1.9,2.55) and (3.35,1.8) .. (p3);
\draw[warm,dashed,thick] (p4) .. controls (1.9,.45) and (3.35,1.2) .. (p2);
\foreach \i in {1,...,4}{
  \draw[ink,thick,preaction={draw=white,line width=3pt}] (aux)--(p\i);
  \node[spin] at (p\i) {$z_\i$};
}
\node[spin,fill=ink!12] at (aux) {$y$};
\draw[ink,thick] (4.8,2.1)--(5.6,2.1);
\draw[warm,dashed,thick] (4.8,1.5)--(5.6,1.5);
\node[anchor=west] at (5.7,2.1) {Four couplings $a$ to $y$};
\node[anchor=west] at (5.7,1.5) {Six couplings $-b$ between visible spins};
\node[anchor=west] at (4.7,.8) {No external fields};
\end{tikzpicture}
\caption{The zero-field quartic gadget before sign adjustment. The two curved edges join opposite visible spins. Summing over $y$ produces a factor proportional to $e^{-Tz_1z_2z_3z_4}$.}
\label{fig:quartic-star}
\end{figure}
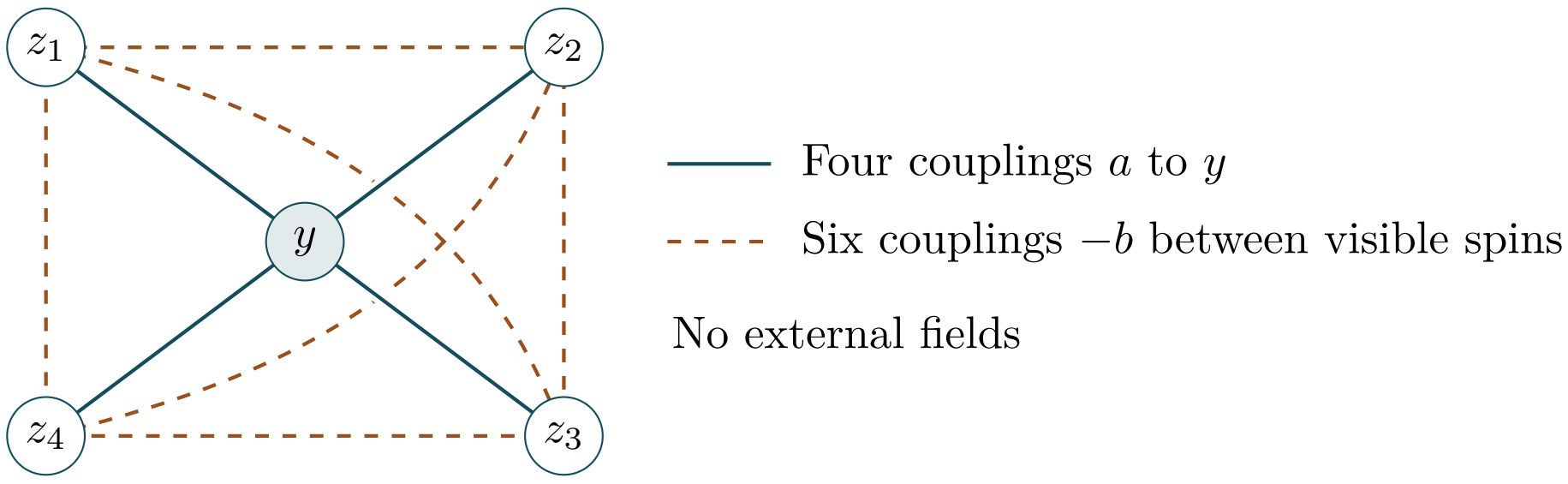

\proofstep{Construction.}
First consider a target log weight $-Tz_1z_2z_3z_4$ with $T>0$. Choose $a$ as in~\eqref{eq:star} and $b=\tfrac18\log\cosh(4a)$. Replace the field $ay$ by $ayz_4$ and each field $-bz_i$ by $-bz_i z_4$ for $i=1,2,3$. With one private auxiliary spin $y$, the resulting log weight is
\[
\begin{aligned}
 L(z,y)
 &=ay\left(z_4+\sum_{i=1}^3 z_i\right)
 -b\left(z_4\sum_{i=1}^3 z_i+\sum_{1\le i<j\le3}z_i z_j\right)\\
 &=ay\sum_{i=1}^4 z_i-b\sum_{1\le i<j\le4}z_i z_j.
\end{aligned}
\]
These ten pair couplings form the complete graph $K_5$ shown in Figure~\ref{fig:quartic-star}.

\proofstep{Effective weight.}
Fix the visible spins and set $\widehat z_i=z_i z_4$ for $i=1,2,3$ and $\widehat y=yz_4$. Since $z_4^2=1$, we recover the cubic log weight
\[
 L(z,y)=a\widehat y\left(1+\sum_{i=1}^3\widehat z_i\right)
 -b\left(\sum_{i=1}^3\widehat z_i+\sum_{1\le i<j\le3}\widehat z_i\widehat z_j\right).
\]
The map $y\mapsto\widehat y$ permutes the two spin values. Applying the cubic identity and using $z_4^3=z_4$ gives
\[
 \sum_{y=\pm1}e^{L(z,y)}
 =C e^{-T\widehat z_1\widehat z_2\widehat z_3}
 =C e^{-Tz_1z_2z_3z_4},
\]
where $C>0$ is independent of the visible spins.

\proofstep{Sign and precision.}
For a target log weight $J\prod_{i=1}^4 t_i$ with $J\ne0$, take $T=|J|$, $z_1=-(\operatorname{sgn}J)t_1$ and $z_i=t_i$ for $i>1$. Then $-T\prod_i z_i=J\prod_i t_i$. For $J>0$ this reverses the signs of the four couplings incident to the first visible spin. For $J<0$ no change is needed. All ten couplings remain bounded for bounded $J$ and can be rounded as above.
%==========================================================================
% Approximating effective couplings with ladders
%==========================================================================
\section{Approximating effective couplings with ladders}\label{app:ladders}
\subsection{The ladder update}
Let $W(u,v)$ be the weight obtained by summing over all interior spins with endpoint signs $u,v$ fixed. By spin reversal there are only two distinct weights, $P=W(+1,+1)$ and $Q=W(+1,-1)$. Thus
\[
 W(u,v)=\sqrt{PQ}\,e^{zuv},\qquad z=\tfrac12\log(P/Q).
\]
Up to a constant factor, the ladder acts as a single edge of strength $z$. After extending the two rails by positive unit edges and adding a rung of strength $b$, write $W'$ for the new endpoint weight and $P',Q'$ for its values on equal and unequal spins. Summing over the old endpoints gives
\[
 W'(u,v)=e^{buv}\sum_{a,c=\pm1} e^{ua+vc}W(a,c).
\]
Grouping the terms according to whether $a=c$ yields
\[
 P'=e^b(2\cosh(2)P+2Q),\qquad Q'=e^{-b}(2P+2\cosh(2)Q).
\]
Since $\tanh z=(P-Q)/(P+Q)$, the new coupling $g_b(z)=\tfrac12\log(P'/Q')$ satisfies~\eqref{eq:ladder}. Indeed,
\[
 \tanh(g_b(z)-b)=\frac{P'e^{-b}-Q'e^b}{P'e^{-b}+Q'e^b}
 =\frac{\cosh 2-1}{\cosh 2+1}\frac{P-Q}{P+Q}
 =\tanh^2(1)\tanh z.
\]
Changing the signs of both rail couplings preserves the update by the substitution $(a,c)\mapsto(-a,-c)$.

\subsection{A common approximation argument}
\begin{lemma}[Ladder approximation by covering and contraction]\label{lem:ladder-cover}
Let $I$ be a fixed compact interval containing zero and let $\mathcal B$ be a fixed finite set of rung strengths containing zero. Suppose $g_b(z)=b+T(z)$, where $T(0)=0$ and $T$ is globally Lipschitz with constant $\rho<1$. If
\[
 I\subseteq\bigcup_{b\in\mathcal B}g_b(I),
\]
then every target in $T(I)$ can be approximated to error $\epsilon$ by $O(\log(1/\epsilon))$ updates starting at zero with final rung absent. For $0<\epsilon<1/2$, if the targets, rung strengths and $T$ on bounded intervals are polynomial-time computable, the sequence can be found in time polynomial in the input length and $1/\epsilon$.
\end{lemma}
\begin{proof}
For a target $z_0\in T(I)$ choose $b_1=0$ and $z_1\in I$ with $z_0=g_{b_1}(z_1)$. The covering condition lets us continue backwards, choosing $b_i\in\mathcal B$ and $z_i\in I$ with $z_{i-1}=g_{b_i}(z_i)$. For $G=g_{b_1}\circ\cdots\circ g_{b_l}$, contraction gives
\[
 |G(0)-z_0|=|G(0)-G(z_l)|\le \rho^l\max_{z\in I}|z|.
\]
Choose $l=O(\log(1/\epsilon))$ so that this bound is below $\epsilon/4$. The innermost update is applied first, so $b_1=0$ omits the outermost rung.

There is no need to compute the inverse steps. Enumerate all $|\mathcal B|^{l-1}$ possible sequences with $b_1=0$. Every intermediate value has magnitude at most $\max_{b\in\mathcal B}|b|/(1-\rho)$. Local evaluation errors of at most $(1-\rho)\epsilon/8$ accumulate to at most $\epsilon/8$. Approximating the target to $\epsilon/8$ thus gives each distance to within $\epsilon/4$. The sequence of least estimated distance has true error below $\epsilon$.
\end{proof}

\subsection{Signed unit couplings}
\begin{proof}[Proof of Lemma~\ref{lem:unit}]
For the update~\eqref{eq:ladder}, set $t=\tanh^2(1)$. Then $T$ is odd and
\[
 0<T'(z)=t\,\frac{1-\tanh^2 z}{1-t^2\tanh^2 z}\le t<16/25.
\]
Since $T(3/2)>1/2$, the three translates of $T(I)$ by $-1,0,1$ cover $I=[-3/2,3/2]$. Lemma~\ref{lem:ladder-cover} therefore applies to every target in $[-1/2,1/2]\subset T(I)$. Each additional update attenuates any previous coupling error by a factor of at most $16/25$. Thus rungs near the endpoints set the coarse value of the coupling, while inner rungs allow progressively finer adjustments. For the length chosen in Section~\ref{sec:proof-unit}, the truncation error is at most $(3/2)(16/25)^\ell<\epsilon/4$. Since $J$ is rational, we can compare it exactly with the rational estimates. With evaluation error at most $\epsilon/4$, the selected sequence has true error below $3\epsilon/4$. The $3^{\ell-1}$ candidates can be checked in polynomial time since $\ell=O(\log(1/\epsilon))$ and $1/\epsilon=100(N+1)$.

For a nonzero input coupling $c_e$, use $m_e=\lceil2|c_e|\rceil$ private ladders targeting $c_e/m_e$. Their endpoint weights multiply, so their effective couplings add. With $N=\sum_e m_e$ and $\epsilon=0.01/(N+1)$ the log errors sum to at most $0.01$. The degree of an old vertex is at most twice its previous local strength plus its previous degree. New vertices have degree at most three. Private interiors and the absent outer rung ensure simplicity. The size is $O(|V|+N\log(N+2))$.
\end{proof}

\ifTemperatureBoundary
%==========================================================================
% Phase gadgets in the nonuniqueness regime
%==========================================================================
\clearpage
\section{Phase gadgets in the nonuniqueness regime}\label{app:phase-gadget}
\begin{proof}[Proof of Lemma~\ref{lem:phase-gadget}]
Fix $\beta>\beta_c$ and let $m=\sqrt{2t-1}/t$ with $t=\tanh\beta$, as derived in Section~\ref{sec:phase-gadgets}.

\proofstep{Construction.}
We specialize the random gadget of~\cite[Section~6]{gsvphase} to degree three. Write $n=|W_+|=|W_-|$ for the size of each side of the core. For the fixed constants $\theta,\psi>0$ in that construction, set
\[
 k=2^{\lfloor\theta\log_2 n\rfloor},\qquad
 \ell=2\left\lfloor \tfrac{\psi}{2}\log_2 n\right\rfloor,\qquad
 m'=k2^\ell.
\]
Add sets $U_+,U_-$ of $m'$ vertices each. Sample two independent uniform perfect matchings between $W_+\cup U_+$ and $W_-\cup U_-$ and a third independent uniform perfect matching between $W_+$ and $W_-$. Thus each core vertex has degree three and each vertex in $U_+\cup U_-$ has degree two, counting multiplicities.

On each side, partition $U_\pm$ into $k$ groups of $2^\ell$ vertices. Identify each group with the leaves of a fresh complete binary tree of depth $\ell$. The leaves now have degree three. The roots have degree two and lie on the same side as their leaves because $\ell$ is even. We designate $r$ roots on the $+$ side as terminals.

\proofstep{Conditional terminal distributions.}
Dividing each edge weight by $e^\beta$ gives the parameters $(B_1,B_2,\lambda)=(e^{-2\beta},e^{-2\beta},1)$. For $\Delta=3$ and $\beta>\beta_c$, Condition~2.3 of~\cite{gsvphase} holds by their Lemma~2.5 (journal numbering). Their Lemma~6.2 (Lemma~19 in the arXiv version) gives, with probability $1-o(1)$, positive mass for each phase and a pointwise relative error at most $\eta=n^{-2\theta}$ for the conditional product approximation on all roots.

The parameters $q^+$ and $q^-$ of that product law are probabilities of spin $-1$ in the two tree phases. By the cavity calculation in Section~\ref{sec:phase-gadgets}, these probabilities are $(1+m)/2$ and $(1-m)/2$. We reverse the phase labels of~\cite{gsvphase}, so $Y=+1$ when $W_+$ has at most as many negative spins as $W_-$. Then the product law on the designated side assigns probability $(1-ym)/2$ to spin $-1$ given $Y=y$. Summing the pointwise bounds over all unused roots gives
\[
 \Pr(S=\sigma\mid Y=y)=(1\pm\eta)\prod_{i=1}^r\frac{1+ym\sigma_i}{2}.
\]

\proofstep{Phase balance.}
For a graph satisfying this estimate, write $q=\Pr(Y=+1)$. At any designated terminal $i$ the relative error implies $|\E[S_i\mid Y=y]-ym|\le\eta$. Zero-field spin reversal gives $\E[S_i]=0$, so
\[
 |(2q-1)m|\le\eta.
\]
As $0<m<1$ is fixed, taking $\eta\le m\epsilon$ establishes both estimates in~\eqref{eq:terminals}. This does not require that spin reversal exchange the phase labels on configurations with tied core spin counts.

\proofstep{Simplicity.}
For the probability bound only, extend the matching on $W_+,W_-$ arbitrarily to a perfect matching on the two sides of size $L=n+m'$. Require each of the two full random matchings in turn to avoid all preceding matchings, including the extension. Given $j$ disjoint preceding matchings, the allowed-edge matrix $A$ has every row and column sum equal to $L-j$. Applying the van der Waerden bound to the doubly stochastic matrix $A/(L-j)$ gives
\[
 \Pr(\text{next matching avoids all previous edges})
 =\frac{\operatorname{per}(A)}{L!}
 \ge \left(1-\frac{j}{L}\right)^L.
\]
Multiplying the bounds for $j=1,2$ gives a lower bound tending to $e^{-3}>0$ for the probability of simplicity. Attaching the trees introduces no repeated edges.

\proofstep{Precision and running time.}
Choose $n$ sufficiently large that
\[
 n^\theta\ge 2r,\qquad n^{-2\theta}\le m\epsilon.
\]
The first inequality ensures $k\ge n^\theta/2\ge r$ despite rounding down. The second gives the accuracy needed for phase balance and the conditional terminal law. Since $m,\theta,\psi$ depend only on the fixed temperature, $n$ and the total size of the trees can be chosen polynomial in $r$ and $1/\epsilon$.

The terminal estimate holds with probability $1-o(1)$ in this same matching-and-tree ensemble, before conditioning on simplicity. Since the simplicity probability is bounded below by a positive constant, conditioning on simplicity therefore leaves failure probability at most $1/16$ for all sufficiently large cores. We test only simplicity. A constant number of attempts suffices to make timeout probability at most $1/16$. Sampling permutations by rejection from binary ranks with a polynomial cutoff costs at most another $1/16$ in total failure probability. The total failure probability is thus at most $3/16$. On timeout the algorithm reports failure.
\end{proof}
\fi
\end{document}